\documentclass[aps,prl,reprint,twocolumn,superscriptaddress,amsmath,amssymb,floatfix]{revtex4-2}

\usepackage{graphicx}
\usepackage{bm}
\usepackage{dcolumn}
\usepackage{booktabs}
\usepackage{microtype}
\usepackage[colorlinks=true,linkcolor=blue,citecolor=blue,urlcolor=blue,hypertexnames=false]{hyperref}

\newcommand{\rcell}[2]{\parbox[t]{#1}{\raggedright #2}}

\begin{document}

\title{Transient Flows Reverse How Polymer Extensibility Controls Drop Breakup}

\newcommand{\xtumath}{School of Mathematics and Computational Science, Xiangtan University, Xiangtan 411105, Hunan, China}
\newcommand{\ncamh}{National Center for Applied Mathematics in Hunan, Xiangtan 411105, Hunan, China}

\author{Yuan Yu}
\email{yuyuan@xtu.edu.cn}
\affiliation{\xtumath}
\affiliation{\ncamh}

\author{Yaolong Yu}
\affiliation{\xtumath}

\author{Yanhui Ding}
\affiliation{\xtumath}

\author{Shi Shu}
\affiliation{\xtumath}

\date{\today}

\begin{abstract}
In slow capillary thinning, more extensible polymer chains sustain filaments longest, guiding additive selection in sprays, printing, and emulsions. Here we show that transient flows reverse this rule at identical linear viscoelasticity. Lowering chain extensibility $b$ from 256 to 16 hastens capillary pinch-off yet more than doubles the critical Weber number in fast three-dimensional eddies, as finite strain locks less extensible chains while the neck is thick. Early locking opens an arrested beads-on-a-string regime where recoiling filaments return elastic energy below the drop scale.
\end{abstract}

\maketitle

Two expectations have long governed droplet fragmentation across multiphase flows and polymer physics. First, in Kolmogorov--Hinze theory~\cite{Kolmogorov1949,Hinze1955}, eddy inertia $\rho_l U_e^2$ across drop diameter $D_0$ competes with capillary pressure $\sigma/D_0$, triggering breakup once $\mathrm{We}=\rho_l U_e^2 D_0/\sigma$ exceeds an $\mathcal{O}(1)$ threshold $\mathrm{We}_{c0}$~\cite{Mukherjee2019,CrialesiEsposito2022,Cannon2024,XuNi2024}, with internal rheology entering classically as monotonic viscous resistance~\cite{Calabrese1986}. Second, because more extensible polymer chains sustain thinning filaments longest on a benchtop rheometer~\cite{Entov1997,Clasen2006,Bhat2010,Dinic2019}, highly extensible additives are routinely chosen to suppress breakup in sprays, printing nozzles, and emulsions~\cite{Keshavarz2016}. Unlike viscous dampers, however, coiled macromolecules store conformational free energy as entropic springs that stiffen steeply near a finite extension ceiling.

Sustained capillary stress and transient flow impulses probe opposite limits of that spring. During slow capillary drainage beyond the relaxation time $\lambda_p$ ($t\gg\lambda_p$), rising Laplace pressure $\sigma/R$ in a neck of radius $R$ stretches chains toward full extension; with modulus $G_{p0}$, terminal extensional viscosity $\eta_{E,\infty}=2G_{p0}\lambda_p b$ grows with dimensionless chain extensibility $b$ (proportional to contour-to-Kuhn length ratio), so filaments of less extensible chains pinch off earliest~\cite{Entov1997,Clasen2006,Wagner2015,Hu2025}. A passing eddy instead imposes finite strain over $\tau_e\ll\lambda_p$: less extensible chains sit closer to their locking ceiling and stiffen while the neck remains thick, whereas highly extensible coils stay compliant until the neck thins toward rupture. Although viscoelasticity is known to inhibit inertial breakup~\cite{Koshy1988,Malipeddi2023} and raise breakup thresholds under confined low-Reynolds-number shear at small $b$~\cite{Gupta2014}, this reversal between capillary drainage and transient inertial flows at matched linear rheology has remained masked: varying molecular weight at fixed concentration alters $G_{p0}$, $\lambda_p$, and $b$ together, while sharp-interface and diffusive phase-field models struggle to conserve mass in thin threads~\cite{Yue2004,Soligo2019,Peng2026}.

\begin{figure*}[t]
\centering
\includegraphics[width=\textwidth]{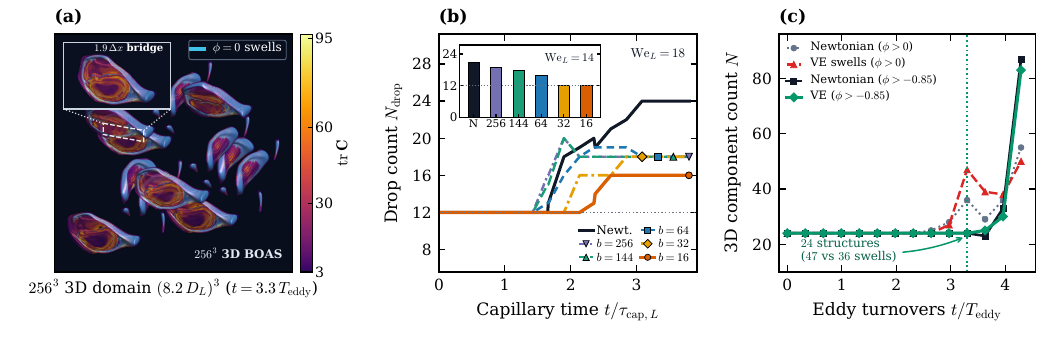}
\caption{Breakup suppression and 3D BOAS connectivity in forced viscoelastic emulsions (Table~\ref{tab:protocols}). (a)~Oblique 3D view of $\phi=-0.82$ colored by interior $\mathrm{tr}\,\bm{C}$ within $2.65\,\Delta x$ of the shell (snapshot peak $96.7$), enclosing cyan swells ($\phi=0$) across all $24$ structures on $256^3$ at turnover $t=3.3\,T_{\mathrm{eddy}}$ ($b=100$); inset: five-swell filament ($\{\phi>-0.85\}$, neck diameter $1.9\,\Delta x$, centerline $\phi=-0.16$, $G_p\simeq 0.19\,G_{p0}$). (b)~Core count $N_{\mathrm{drop}}(\phi>0)$ at $\mathrm{We}_L=18$ ($96^3$); inset: peak counts at $\mathrm{We}_L=14$. (c)~Connected 3D components at $\{\phi>0\}$ (swells) and $\{\phi>-0.85\}$ (structures) on $256^3$ ($24$ structures; $47$ viscoelastic swells versus $36$ Newtonian cores at $3.3\,T_{\mathrm{eddy}}$, dotted).}
\label{fig:fig1}
\end{figure*}

\begin{figure}[t]
\centering
\includegraphics[width=\columnwidth]{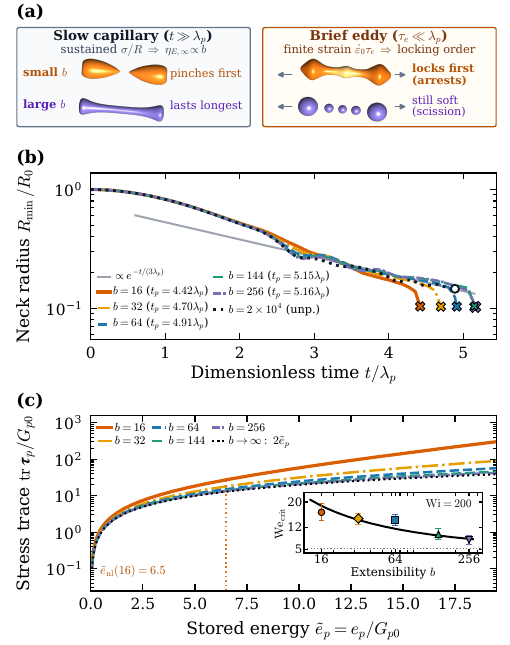}
\caption{Opposite extensibility orderings under capillary drainage and finite eddy strain. (a)~Loading contrast: sustained capillary squeezing ($t\gg\lambda_p$) probes $\eta_{E,\infty}\propto b$, whereas a brief eddy ($\tau_e\ll\lambda_p$) imposes finite strain $\dot{\varepsilon}_0\tau_e$ so less extensible chains (smaller $b$) lock first. (b)~Axisymmetric capillary thinning~\cite{Clasen2006}: on $96\times 288$, filaments with $b=16\text{--}256$ reach $R_{\min}=1.10\,\Delta x$ monotonically at $t_p/\lambda_p=4.42\text{--}5.16$ (crosses), whereas the $b=2\times 10^4$ filament ($128\times 384$) stays on the exponential plateau past $4.89\,\lambda_p$ (open circle). (c)~Affine FENE-P stress--energy relation [Eq.~\eqref{eq:inversion}]; inset: inverted 3D thresholds $\mathrm{We}_{\mathrm{crit}}$ across $b\in[16,256]$ at $\mathrm{Wi}=200$ with Eq.~\eqref{eq:boundary}.}
\label{fig:fig2}
\end{figure}

\begin{figure}[t]
\centering
\includegraphics[width=\columnwidth]{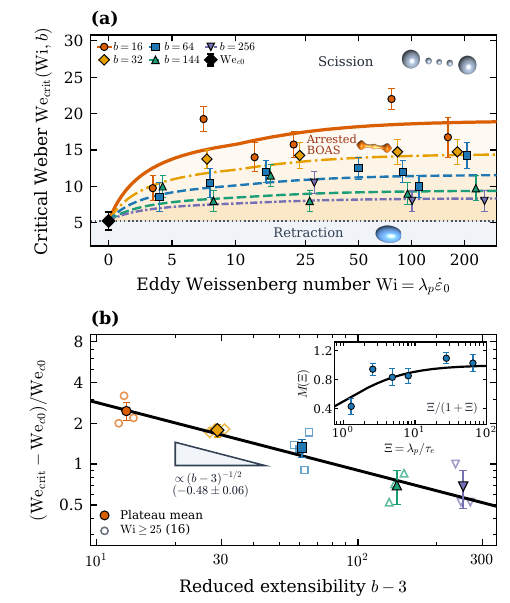}
\caption{Three-regime breakup map and $(b-3)^{-1/2}$ scaling across 3D encounters. (a)~Twenty-six transition brackets $[\mathrm{We}_{\mathrm{lo}},\mathrm{We}_{\mathrm{hi}}]$ at $\mathrm{Ec}=0.145$ (horizontally offset at shared $\mathrm{Wi}$) separating arrested BOAS dumbbells from scission above the Newtonian retraction boundary $\mathrm{We}_{c0}=5.25\pm 1.25$ (diamond, dotted), with one-parameter crossover curves [Eq.~\eqref{eq:boundary}] and 3D state icons. (b)~Normalized excess threshold $(\mathrm{We}_{\mathrm{crit}}-\mathrm{We}_{c0})/\mathrm{We}_{c0}$ versus $b-3$ for $\mathrm{Wi}\ge 25$ ($16$ brackets, open; $b$ means, filled) against $(b-3)^{-1/2}$ scaling (solid; slope $-0.48\pm 0.06$); inset: weighted activation $M(\Xi)$ versus $\Xi=\lambda_p/\tau_e$.}
\label{fig:fig3}
\end{figure}

\begin{figure}[tb]
\centering
\includegraphics[width=\columnwidth]{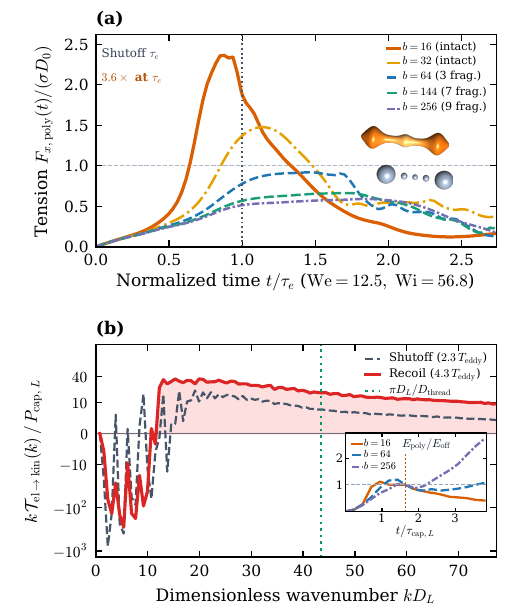}
\caption{Matched-pulse neck tension and recoil energy transfer. (a)~Midplane tension $F_{x,\mathrm{poly}}(t)/(\sigma D_0)$ across $b\in\{16,32,64,144,256\}$ under an identical 3D pulse at matched $(G_{p0},\lambda_p)$ [$\mathrm{We}=12.5$, $\mathrm{Wi}=56.8$, $W_{\mathrm{ext}}/(\sigma D_0^2)\simeq 0.52$], giving $3.6\times$ higher shutoff tension at $b=16$ (intact dumbbell, top) than at $b=256$ ($9$ $\{\phi>-0.25\}$ / $5$ core fragments, bottom). (b)~Premultiplied cospectrum $k\,\mathcal{T}_{\mathrm{el}\to\mathrm{kin}}(k)/P_{\mathrm{cap},L}$ ($P_{\mathrm{cap},L}=\sigma D_L^2/\tau_{\mathrm{cap},L}$, symmetric log, linear $\pm 10$) on $256^3$, separating stretching ($k D_L\lesssim 11$, $-174\,P_{\mathrm{cap},L}$) from recoil ($k D_L\gtrsim 12$, $+47.3\,P_{\mathrm{cap},L}$; dotted: $\pi D_L/D_{\mathrm{thread}}\simeq 43.5$); inset: $E_{\mathrm{poly}}(t)/E_{\mathrm{off}}$ at $\mathrm{We}_L=18$ ($96^3$, shutoff $1.65\,\tau_{\mathrm{cap},L}$).}
\label{fig:fig4}
\end{figure}

Here we isolate chain extensibility $b$ across viscoelastic drops sharing identical linear viscoelasticity $(G_{p0},\lambda_p)$ using a mass-conserving continuum formulation~\cite{Peterlin1966,Warner1972,Oono1988,Blowey1991}. In forced three-dimensional (3D) emulsions, lowering $b$ suppresses core breakup while strong driving draws drops into multibead 3D beads-on-a-string (BOAS) structures (Fig.~\ref{fig:fig1}). Across $b\in[16,\allowbreak 2\times 10^4]$, lowering $b$ from $256$ to $16$ hastens capillary pinch-off yet more than doubles the critical Weber number in fast 3D eddies, and triples it relative to $b=2\times 10^4$ (Fig.~\ref{fig:fig2}). An exact stress--energy identity generalizes this ordering across finite-contour entropic springs from flexible coils to semiflexible biopolymers~\cite{Marko1995}. Under identical pulses, early locking builds $3.6$-fold higher neck tension and opens an arrested BOAS regime whose excess threshold scales as $(b-3)^{-1/2}$ at large eddy Deborah number $\Xi=\lambda_p/\tau_e$ (Fig.~\ref{fig:fig3}), while recoiling filaments return elastic energy below the drop scale (Fig.~\ref{fig:fig4}).

\emph{Model and protocols.}---We consider an incompressible binary fluid with phase field $\phi(\bm{x},t)\in[-1,1]$ ($+1$ drop, $-1$ carrier), solenoidal velocity $\bm{u}$, and finitely extensible nonlinear elastic (FENE-P) conformation tensor $\bm{C}$ inside the drop ($\bm{C}=\bm{I}$ at rest, $\mathrm{tr}\,\bm{C}<b$)~\cite{Peterlin1966,Warner1972}. Capillary forces of surface tension $\sigma$ derive from the double-obstacle functional $\mathcal{F}_{\mathrm{DO}}[\phi]$~\cite{Oono1988,Blowey1991}, which enforces $\phi=\pm 1$ outside a shell of thickness $\pi\epsilon$ without bulk diffusive mass loss (Appendix~A). With modulus $G_p(\phi)=G_{p0}$ in the drop and $0$ in the carrier, conformational free-energy density
\begin{equation}
e_p(\bm{C}) = \frac{G_p(\phi)}{2}\biggl[(b-3)\ln\frac{b-3}{b-\mathrm{tr}\,\bm{C}} - \ln\det\bm{C}\biggr]
\label{eq:free_energy}
\end{equation}
yields polymer stress $\bm{\tau}_p = G_p(\phi)[f(\mathrm{tr}\,\bm{C})\bm{C}-\bm{I}]$ with $f(S)=(b-3)/(b-S)$, relaxing over $\lambda_p$ (Appendix~B; Fig.~\ref{fig:em_bench}). Three protocols probe distinct regimes (Table~\ref{tab:protocols}): axisymmetric capillary thinning of radius $R_0$ ($t\gg\lambda_p$, $t_c=\sqrt{\rho_l R_0^3/\sigma}$); isolated 3D encounters at matched $\rho_l$ and $\eta_s$ between a drop of diameter $D_0=2R_0$ ($\tau_{\mathrm{cap}}=t_c$) and a solenoidal straining eddy of speed $U_e$, strain rate $\dot{\varepsilon}_0 = 1.51\,U_e/D_0$, and duration $\tau_e = 2.05\,D_0/U_e$ ($\dot{\varepsilon}_0\tau_e = 3.10$); and polydisperse emulsions in unsteady 3D Taylor--Green flow of speed $U_L$, large-drop diameter $D_L$ ($\tau_{\mathrm{cap},L}=\sqrt{\rho_l(D_L/2)^3/\sigma}$, turnover $T_{\mathrm{eddy}}$~\cite{SM}), and $\mathrm{We}_L=\rho_l U_L^2 D_L/\sigma$. Control parameters are $\mathrm{We}=\rho_l U_e^2 D_0/\sigma$, $\mathrm{Wi}=\lambda_p\dot{\varepsilon}_0$, $\mathrm{Ec}=G_{p0}D_0/\sigma$, $\mathrm{Oh}_s=\eta_s/\sqrt{\rho_l\sigma D_0}\lesssim 0.053$ ($\mathrm{Re}=\rho_l U_e D_0/\eta_s\in[125,538]$), and $b$.

\emph{Emulsion breakup arrest.}---In forced polydisperse emulsions, lowering $b$ suppresses core breakup monotonically across five matched-$(G_{p0},\lambda_p)$ fluids and a Newtonian control (Fig.~\ref{fig:fig1}). Twelve bimodal-size drops at $\mathrm{We}_L=14$ reach peak counts of $21$ cores ($\phi>0$) in the Newtonian control and $19$ at $b=256$, yet end intact ($12$ cores and $12$ $\{\phi>-0.25\}$ supports) at $b=32$ and $16$ [Fig.~\ref{fig:fig1}(b), inset]. At $\mathrm{We}_L=18$, peak $N_{\mathrm{drop}}(\phi>0)$ decreases monotonically from $24$ (Newtonian) and $20$ ($b=256,144$) to $16$ ($b=16$) [Fig.~\ref{fig:fig1}(b)], settling to $18$ cores ($b\ge 32$) and $16$ ($b=16$) versus $24$ (Newtonian), while final $\{\phi>-0.25\}$ supports fall from $24$ to $18$ ($b\ge 32$) and $19$ ($b=16$)~\cite{SM}. For $24$ drops driven supercritically on $256^3$ ($\mathrm{We}_L\simeq 176$, $b=100$) alongside a Newtonian control, stretching forms multibead 3D BOAS filaments with $\mathrm{tr}\,\bm{C}$ reaching $96.8$ [Figs.~\ref{fig:fig1}(a) and \ref{fig:fig1}(c)]: at $t=3.3\,T_{\mathrm{eddy}}$, both runs retain $24$ structures at $\{\phi>-0.85\}$ (Appendix~A), while elasticity forms $47$ swells ($\phi>0$) across nine multibead filaments~\cite{Keshavarz2016} versus $36$ Newtonian cores.

\emph{Extensibility reversal.}---Slow capillary drainage and brief 3D eddy encounters rank chain extensibility in opposite order [Fig.~\ref{fig:fig2}(a)]. During capillary thinning at matched $(G_{p0},\lambda_p)$, finite-$b$ filaments on $96\times 288$ depart from $e^{-t/(3\lambda_p)}$ and reach $R_{\min}=1.10\,\Delta x\simeq 0.10 R_0$ monotonically from $t_p=4.42\lambda_p$ ($b=16$) to $5.16\lambda_p$ ($b=256$), matching 1D slender-filament ordering, whereas the $b=2\times 10^4$ filament on $128\times 384$ ($b=16$ pinching at $4.67\lambda_p$) stays on the exponential plateau past $4.89\lambda_p$ [Fig.~\ref{fig:fig2}(b); Appendix~B]. Transient 3D encounters invert how the critical Weber number $\mathrm{We}_{\mathrm{crit}}$ ranks with $b$ once $\tau_e\ll\lambda_p$: slow pulses at $\mathrm{Wi}=4$ ($\Xi=1.29$) show no $b$ ordering ($\mathrm{We}_{\mathrm{crit}}=9.8\pm 1.8$ at $b=16$ versus $10.0\pm 1.5$ at $b=144$), whereas $\mathrm{Wi}\ge 25$ produces strong inversion~\cite{SM}. Sweeping $U_e$ at fixed $(G_{p0},\lambda_p)$ ($\lambda_p/\tau_{\mathrm{cap}}=30$) raises $\mathrm{We}_{\mathrm{crit}}$ from $[5.5,8.5]$ ($b=2\times 10^4$) and $[6.5,9.5]$ ($b=256$) to $[17.5,20.5]$ for tip satellites at $b=16$, while the main filament stays continuous past $\mathrm{We}=23.5$~\cite{SM}. At fixed $\mathrm{Wi}$, $\mathrm{We}_{\mathrm{crit}}$ increases more than twofold from $b=256$ to $16$ at $\mathrm{Wi}=200$ [$8.0\pm 1.5$ to $16.8\pm 2.8$; Fig.~\ref{fig:fig2}(c), inset] and $2.75$-fold at $\mathrm{Wi}=90$ ($[6.5,9.5]$ to $[20.5,23.5]$; $>3\times$ above $[5.5,7.5]$ at $b=2\times 10^4$).

This reversal follows from entropic elasticity with a finite extension ceiling. For deformation fast compared with $\lambda_p$, coils stretch nearly affinely from rest with $\det\bm{C}=1$. Equation~\eqref{eq:free_energy} gives stored elastic energy per unit modulus $\tilde{e}_p \equiv e_p/G_{p0} = \frac{1}{2}(b-3)\ln f$, and eliminating strain yields the exact stress--energy identity
\begin{equation}
\frac{\mathrm{tr}\,\bm{\tau}_p}{G_{p0}} = b\biggl[\exp\!\left(\frac{2\tilde{e}_p}{b-3}\right) - 1\biggr], \quad \left.\frac{\partial(\mathrm{tr}\,\bm{\tau}_p/G_{p0})}{\partial b}\right|_{\tilde{e}_p} < 0,
\label{eq:inversion}
\end{equation}
for every $\tilde{e}_p>0$ and $b>3$ [Fig.~\ref{fig:fig2}(c)], with normal-stress difference $N_1=\tau_{p,zz}-\tau_{p,rr}$ obeying $\partial_b(N_1/G_{p0})|_{\tilde{e}_p}<0$. More generally, any entropic spring of fractional extension $x\in(0,1)$ and potential $\tilde{e}_p = c_0 b\,\Phi(x)$ ($c_0>0$) develops axial stress $\tau_{\mathrm{ax}}$ satisfying $(\tau_{\mathrm{ax}}/G_{p0})/\tilde{e}_p = x\Phi'(x)/\Phi(x)$, whose strict growth with $x$ ensures $\partial_b(\tau_{\mathrm{ax}}/G_{p0})|_{\tilde{e}_p}<0$ for Warner FENE and Marko--Siggia wormlike force laws~\cite{Marko1995}, as confirmed in 3D Brownian ensembles~\cite{SM}. At fixed strain ($\mathrm{tr}\,\bm{C}>3$), $\partial_b f|_{\mathrm{tr}\,\bm{C}} < 0$ reinforces this ordering while polymer stress stiffens exponentially above $\tilde{e}_{\mathrm{nl}}=(b-3)/2$. Local neck data at $t=\tau_e$ under an identical pulse [$\mathrm{We}=12.5$, $\mathrm{Wi}=56.8$; Fig.~\ref{fig:fig4}(a)] confirm this mechanism: across $b\in[16,256]$, $\tilde{e}_p\in[13.1,18.2]$ varies non-monotonically ($13.1$ at $b=16$) whereas $N_1/G_{p0}$ drops from $83.3$ ($b=16$) and $58.0$ ($b=32$) to $21.7$ ($b=256$), with $f\tau_e/\lambda_p\lesssim 0.76$ through shutoff and $\max\mathrm{tr}\,\bm{C}/b\le 0.9992$ across all encounters during recoil~\cite{SM}. With $\eta_{p0}=G_{p0}\lambda_p$ matched and $\tau_e/\lambda_p \lesssim 0.124$ ($\mathrm{Wi}\ge 25$) too brief for steady drainage at $\eta_{E,\infty}\propto b$, less extensible chains lock near $\lambda_{\max}\simeq\sqrt{b}$ while the neck remains thick.

\emph{Three-regime breakup boundary.}---Adding polymer splits the Newtonian threshold $\mathrm{We}_{c0}=5.25\pm 1.25$ into retraction ($\mathrm{We}\le\mathrm{We}_{c0}$) and scission ($\mathrm{We}>\mathrm{We}_{\mathrm{crit}}$) boundaries enclosing arrested 3D BOAS dumbbells, $\mathrm{We}_{c0}<\mathrm{We}\le\mathrm{We}_{\mathrm{crit}}$, evaluated $2.85\,\tau_{\mathrm{cap}}$ after shutoff [Fig.~\ref{fig:fig3}(a)]. Thirty-two transition brackets $[\mathrm{We}_{\mathrm{lo}},\mathrm{We}_{\mathrm{hi}}]$ from $102$ baseline encounters across $b\in\{16,\allowbreak 32,\allowbreak 64,\allowbreak 144,\allowbreak 256\}$ and $\mathrm{Ec}\in\{0.0725,\allowbreak 0.145,\allowbreak 0.290\}$ map this boundary, supplemented by $b=2\times 10^4$ and grid-refined runs (Table~\ref{tab:protocols}; Appendix~C).
Above the coil--stretch transition~\cite{deGennes1974}, uniaxial locking at $\lambda_{\max}^2-3\simeq b-3$ restricts the neck cross section to $A_{\mathrm{lock}}/D_0^2\sim\lambda_{\max}^{-1}\propto (b-3)^{-1/2}$ by volume conservation; under bounded eddy energy (where $\tilde{e}_p$ does not grow with $b$), steep Warner stiffening sustains a characteristic arresting stress across $A_{\mathrm{lock}}$, giving $(\mathrm{We}_{\mathrm{crit}}-\mathrm{We}_{c0})/\mathrm{We}_{c0}\propto (b-3)^{-1/2}$. Across all $16$ brackets at $\mathrm{Wi}\ge 25$ ($\mathrm{Ec}=0.145$), an unconstrained log--log fit against $b-3$ gives slope $-0.48\pm 0.06$, or $-0.51\pm 0.10$ propagating $\mathrm{We}_{c0}$ and bracket widths [Fig.~\ref{fig:fig3}(b)]. Defining the eddy Deborah number $\Xi := \lambda_p/\tau_e = \mathrm{Wi}/(\dot{\varepsilon}_0\tau_e)$ ($\dot{\varepsilon}_0\tau_e=3.10$, no fitted timescale) yields a one-parameter saturating crossover across $\Xi\ge 1.29$,
\begin{equation}
\mathrm{We}_{\mathrm{crit}}(\mathrm{Wi},b) = \mathrm{We}_{c0}\biggl[1 + \frac{A}{\sqrt{b-3}}\frac{\Xi}{1+\Xi}\biggr],
\label{eq:boundary}
\end{equation}
with dimensionless amplitude $A(\mathrm{Ec})$. At $\mathrm{Ec}=0.145$, $A=9.45$ ($9.83\pm 0.49$ by least squares~\cite{SM}) captures $17/26$ brackets (rms deviation $1.90$) and gives $\mathrm{We}_{\mathrm{crit}}=5.60$ inside the $b=2\times 10^4$ bracket $[5.5,7.5]$. Once $\Xi\gtrsim 1$, Eq.~\eqref{eq:boundary} saturates, while inertial--elastic oscillations introduce localized variations with $\mathrm{Wi}$ at small $b$ [Fig.~\ref{fig:fig3}(a)]. Varying $G_{p0}$ fourfold across $\mathrm{Ec}\in\{0.0725,0.145,0.290\}$ at $\mathrm{Wi}=90$ preserves $\mathrm{We}_{\mathrm{crit}}(16)>\mathrm{We}_{\mathrm{crit}}(64)>\mathrm{We}_{\mathrm{crit}}(144)$ at every $\mathrm{Ec}$, with $A(\mathrm{Ec})=9.45\sqrt{\mathrm{Ec}/0.145}$ capturing $4/6$ brackets at $\mathrm{Ec}\neq 0.145$~\cite{SM}.

\emph{Neck locking and sub-drop recoil transfer.}---Applying an identical 3D pulse at matched $(G_{p0},\lambda_p)$ [$\mathrm{We}=12.5$, $\mathrm{Wi}=56.8$, $\lambda_p/\tau_{\mathrm{cap}}=30$, $W_{\mathrm{ext}}/(\sigma D_0^2)\simeq 0.52$] exposes locking directly [Fig.~\ref{fig:fig4}(a)]: drops with $b=256$ and $144$ break into nine and seven $\{\phi>-0.25\}$ fragments while those with $b=32$ and $16$ arrest as intact dumbbells. Midplane tension $F_{x,\mathrm{poly}}(t)/(\sigma D_0)$ with $F_{x,\mathrm{poly}}=\int_{x=L_x/2}\tau_{p,xx}\,\mathrm{d}y\,\mathrm{d}z$~\cite{SM} rises steeply for $b=16$ and $32$ as $\mathrm{tr}\,\bm{C}\to b$ before shutoff, reaching $1.88$ versus $0.52$ at $t=\tau_e$ ($3.6\times$ higher shutoff tension, $3.4\text{--}3.8\times$ at $D_0/\Delta x=20$~\cite{SM}) and peaking at $2.36$ ($b=16$) versus $0.59$ ($b=256$) so that the locked filament rebounds intact while high-$b$ ligaments drain. Once forcing ceases, recoiling filaments return elastic energy to small-scale flow~\cite{Perlekar2006,Dubief2013}. In the $256^3$ emulsion ($P_{\mathrm{cap},L}=\sigma D_L^2/\tau_{\mathrm{cap},L}$), the collocated cospectrum $\int_0^\infty \mathcal{T}_{\mathrm{el}\to\mathrm{kin}}(k,t)\,\mathrm{d}k = \int_\Omega \bm{u}_c\cdot(\nabla\cdot\bm{\tau}_p)_c\,\mathrm{d}\bm{x}$ splits by scale [Fig.~\ref{fig:fig4}(b)]: at $4.3\,T_{\mathrm{eddy}}$, residual stretching absorbs $-174\,P_{\mathrm{cap},L}$ across $k D_L\lesssim 11$, whereas recoiling filaments inject $+47.3\,P_{\mathrm{cap},L}$ across $k D_L\gtrsim 12$ (net $-127\,P_{\mathrm{cap},L}$) past $\pi D_L/D_{\mathrm{thread}}\simeq 43.5$. Unlike homogeneous polymer turbulence~\cite{Valente2014,Rosti2023,Garg2025} or rigid-fiber suspensions~\cite{Olivieri2020}, droplet recoil concentrates positive transfer near the thread diameter ($k_\perp D_{\mathrm{thread}}/\pi = 0.75\pm 0.08$~\cite{SM}).
At $\mathrm{We}_L=18$ ($96^3$), elastic energy $E_{\mathrm{poly}}(t)=\int_\Omega e_p\,\mathrm{d}\bm{x}$ drops by $59\%$ ($b=16$) and $35\%$ ($b=32$) after shutoff while residual flow stretches chains in fragmented high-$b$ runs, leaving the $b=16$ emulsion with $17.2\%$ higher final kinetic energy than the Newtonian control [Fig.~\ref{fig:fig4}(b), inset]~\cite{SM}.

These predictions can be tested in low-viscosity drops ($\mathrm{Oh}_s\lesssim 0.04$) of unentangled semidilute polymers with $\eta_{p0}/\eta_s\gtrsim 4$ and $\mathrm{De}_{\mathrm{rec}}=\lambda_p/\tau_{\mathrm{cap}}\gtrsim 2$, such as semiflexible xanthan~\cite{Sato1984} or hyaluronate~\cite{Chakrabarti2020} ($b\sim 10\text{--}500$; Appendix~C). For xanthan ($b\simeq 16$) paired with flexible poly(ethylene oxide) ($b\simeq 1.4\times 10^4$) at matched $(G_{p0},\lambda_p)$ ($\mathrm{Ec}=0.225$, $\mathrm{De}_{\mathrm{rec}}\simeq 11$), sweeping $U_e$ in a pulsed cross-slot or vortex encounter along $\mathrm{Wi}\propto\sqrt{\mathrm{We}}$ predicts a $3.6$-fold threshold reversal ($\mathrm{We}_{\mathrm{crit}}^*=20.6$ at $\mathrm{Wi}^*\simeq 26.5$ versus $5.7$ at $\mathrm{Wi}^*\simeq 14$), observable via shadowgraphy, velocimetry, and birefringence~\cite{SM}. More broadly, whereas classical extensions of Kolmogorov--Hinze theory treat internal viscosity~\cite{Calabrese1986} or elasticity~\cite{Koshy1988,Malipeddi2023} as a monotonic resistance to breakup, finite-contour entropic elasticity reverses the ranking of chain extensibility across loading protocols: sustained capillary drainage favors high extensibility, whereas transient straining flows favor less extensible chains that lock early.

\begin{acknowledgments}
This work was supported by the National Natural Science Foundation of China (Grant Nos.~12101527 and 12371373), the Natural Science Foundation of Hunan Province (Grant No.~2026JJ60005), and the Science and Technology Innovation Program of Hunan Province (Grant No.~2026RC3172).
\end{acknowledgments}

\emph{Data availability.}---There are no publicly available research data or software supporting this manuscript. Requests for further information or data should be sent to the authors.

\emph{AI use disclosure.}---Claude (Anthropic, v4), Gemini (Google, v2.5 Pro), and GPT (OpenAI, v5) assisted with prose editing and symbolic algebra checks; the authors conceived, directed, and verified all research and text, taking full responsibility.

\bibliography{references}

\begin{thebibliography}{37}%
\makeatletter
\providecommand \@ifxundefined [1]{%
 \@ifx{#1\undefined}
}%
\providecommand \@ifnum [1]{%
 \ifnum #1\expandafter \@firstoftwo
 \else \expandafter \@secondoftwo
 \fi
}%
\providecommand \@ifx [1]{%
 \ifx #1\expandafter \@firstoftwo
 \else \expandafter \@secondoftwo
 \fi
}%
\providecommand \natexlab [1]{#1}%
\providecommand \enquote  [1]{``#1''}%
\providecommand \bibnamefont  [1]{#1}%
\providecommand \bibfnamefont [1]{#1}%
\providecommand \citenamefont [1]{#1}%
\providecommand \href@noop [0]{\@secondoftwo}%
\providecommand \href [0]{\begingroup \@sanitize@url \@href}%
\providecommand \@href[1]{\@@startlink{#1}\@@href}%
\providecommand \@@href[1]{\endgroup#1\@@endlink}%
\providecommand \@sanitize@url [0]{\catcode `\\12\catcode `\$12\catcode
  `\&12\catcode `\#12\catcode `\^12\catcode `\_12\catcode `\%12\relax}%
\providecommand \@@startlink[1]{}%
\providecommand \@@endlink[0]{}%
\providecommand \url  [0]{\begingroup\@sanitize@url \@url }%
\providecommand \@url [1]{\endgroup\@href {#1}{\urlprefix }}%
\providecommand \urlprefix  [0]{URL }%
\providecommand \Eprint [0]{\href }%
\providecommand \doibase [0]{https://doi.org/}%
\providecommand \selectlanguage [0]{\@gobble}%
\providecommand \bibinfo  [0]{\@secondoftwo}%
\providecommand \bibfield  [0]{\@secondoftwo}%
\providecommand \translation [1]{[#1]}%
\providecommand \BibitemOpen [0]{}%
\providecommand \bibitemStop [0]{}%
\providecommand \bibitemNoStop [0]{.\EOS\space}%
\providecommand \EOS [0]{\spacefactor3000\relax}%
\providecommand \BibitemShut  [1]{\csname bibitem#1\endcsname}%
\let\auto@bib@innerbib\@empty
%</preamble>
\bibitem [{\citenamefont {Kolmogorov}(1949)}]{Kolmogorov1949}%
  \BibitemOpen
  \bibfield  {author} {\bibinfo {author} {\bibfnamefont {A.~N.}\ \bibnamefont
  {Kolmogorov}},\ }\bibfield  {title} {\bibinfo {title} {On the breakage of
  drops in a turbulent flow},\ }\href@noop {} {\bibfield  {journal} {\bibinfo
  {journal} {Dokl. Akad. Nauk SSSR}\ }\textbf {\bibinfo {volume} {66}},\
  \bibinfo {pages} {825} (\bibinfo {year} {1949})}\BibitemShut {NoStop}%
\bibitem [{\citenamefont {Hinze}(1955)}]{Hinze1955}%
  \BibitemOpen
  \bibfield  {author} {\bibinfo {author} {\bibfnamefont {J.~O.}\ \bibnamefont
  {Hinze}},\ }\bibfield  {title} {\bibinfo {title} {Fundamentals of the
  hydrodynamic mechanism of splitting in dispersion processes},\ }\href
  {https://doi.org/10.1002/aic.690010303} {\bibfield  {journal} {\bibinfo
  {journal} {AIChE J.}\ }\textbf {\bibinfo {volume} {1}},\ \bibinfo {pages}
  {289} (\bibinfo {year} {1955})}\BibitemShut {NoStop}%
\bibitem [{\citenamefont {Mukherjee}\ \emph {et~al.}(2019)\citenamefont
  {Mukherjee}, \citenamefont {Safdari}, \citenamefont {Shardt}, \citenamefont
  {Kenjere{\v{s}}},\ and\ \citenamefont {Van~den Akker}}]{Mukherjee2019}%
  \BibitemOpen
  \bibfield  {author} {\bibinfo {author} {\bibfnamefont {S.}~\bibnamefont
  {Mukherjee}}, \bibinfo {author} {\bibfnamefont {A.}~\bibnamefont {Safdari}},
  \bibinfo {author} {\bibfnamefont {O.}~\bibnamefont {Shardt}}, \bibinfo
  {author} {\bibfnamefont {S.}~\bibnamefont {Kenjere{\v{s}}}},\ and\ \bibinfo
  {author} {\bibfnamefont {H.~E.~A.}\ \bibnamefont {Van~den Akker}},\
  }\bibfield  {title} {\bibinfo {title} {Droplet-turbulence interactions and
  quasi-equilibrium dynamics in turbulent emulsions},\ }\href
  {https://doi.org/10.1017/jfm.2019.654} {\bibfield  {journal} {\bibinfo
  {journal} {J. Fluid Mech.}\ }\textbf {\bibinfo {volume} {878}},\ \bibinfo
  {pages} {221} (\bibinfo {year} {2019})}\BibitemShut {NoStop}%
\bibitem [{\citenamefont {Crialesi-Esposito}\ \emph {et~al.}(2022)\citenamefont
  {Crialesi-Esposito}, \citenamefont {Rosti}, \citenamefont {Chibbaro},\ and\
  \citenamefont {Brandt}}]{CrialesiEsposito2022}%
  \BibitemOpen
  \bibfield  {author} {\bibinfo {author} {\bibfnamefont {M.}~\bibnamefont
  {Crialesi-Esposito}}, \bibinfo {author} {\bibfnamefont {M.~E.}\ \bibnamefont
  {Rosti}}, \bibinfo {author} {\bibfnamefont {S.}~\bibnamefont {Chibbaro}},\
  and\ \bibinfo {author} {\bibfnamefont {L.}~\bibnamefont {Brandt}},\
  }\bibfield  {title} {\bibinfo {title} {Modulation of homogeneous and
  isotropic turbulence in emulsions},\ }\href
  {https://doi.org/10.1017/jfm.2022.179} {\bibfield  {journal} {\bibinfo
  {journal} {J. Fluid Mech.}\ }\textbf {\bibinfo {volume} {940}},\ \bibinfo
  {pages} {A19} (\bibinfo {year} {2022})}\BibitemShut {NoStop}%
\bibitem [{\citenamefont {Cannon}\ \emph {et~al.}(2024)\citenamefont {Cannon},
  \citenamefont {Soligo},\ and\ \citenamefont {Rosti}}]{Cannon2024}%
  \BibitemOpen
  \bibfield  {author} {\bibinfo {author} {\bibfnamefont {I.}~\bibnamefont
  {Cannon}}, \bibinfo {author} {\bibfnamefont {G.}~\bibnamefont {Soligo}},\
  and\ \bibinfo {author} {\bibfnamefont {M.~E.}\ \bibnamefont {Rosti}},\
  }\bibfield  {title} {\bibinfo {title} {Morphology of clean and
  surfactant-laden droplets in homogeneous isotropic turbulence},\ }\href
  {https://doi.org/10.1017/jfm.2024.380} {\bibfield  {journal} {\bibinfo
  {journal} {J. Fluid Mech.}\ }\textbf {\bibinfo {volume} {987}},\ \bibinfo
  {pages} {A31} (\bibinfo {year} {2024})}\BibitemShut {NoStop}%
\bibitem [{\citenamefont {Xu}\ \emph {et~al.}(2024)\citenamefont {Xu},
  \citenamefont {Qi}, \citenamefont {Zhong}, \citenamefont {Tan}, \citenamefont
  {Wu},\ and\ \citenamefont {Ni}}]{XuNi2024}%
  \BibitemOpen
  \bibfield  {author} {\bibinfo {author} {\bibfnamefont {X.}~\bibnamefont
  {Xu}}, \bibinfo {author} {\bibfnamefont {Y.}~\bibnamefont {Qi}}, \bibinfo
  {author} {\bibfnamefont {S.}~\bibnamefont {Zhong}}, \bibinfo {author}
  {\bibfnamefont {S.}~\bibnamefont {Tan}}, \bibinfo {author} {\bibfnamefont
  {Q.}~\bibnamefont {Wu}},\ and\ \bibinfo {author} {\bibfnamefont
  {R.}~\bibnamefont {Ni}},\ }\bibfield  {title} {\bibinfo {title}
  {Intermittency of bubble deformation in turbulence},\ }\href
  {https://doi.org/10.1103/PhysRevLett.133.214001} {\bibfield  {journal}
  {\bibinfo  {journal} {Phys. Rev. Lett.}\ }\textbf {\bibinfo {volume} {133}},\
  \bibinfo {pages} {214001} (\bibinfo {year} {2024})}\BibitemShut {NoStop}%
\bibitem [{\citenamefont {Calabrese}\ \emph {et~al.}(1986)\citenamefont
  {Calabrese}, \citenamefont {Chang},\ and\ \citenamefont
  {Dang}}]{Calabrese1986}%
  \BibitemOpen
  \bibfield  {author} {\bibinfo {author} {\bibfnamefont {R.~V.}\ \bibnamefont
  {Calabrese}}, \bibinfo {author} {\bibfnamefont {T.~P.~K.}\ \bibnamefont
  {Chang}},\ and\ \bibinfo {author} {\bibfnamefont {P.~T.}\ \bibnamefont
  {Dang}},\ }\bibfield  {title} {\bibinfo {title} {Drop breakup in turbulent
  stirred-tank contactors. {Part I}: Effect of dispersed-phase viscosity},\
  }\href {https://doi.org/10.1002/aic.690320416} {\bibfield  {journal}
  {\bibinfo  {journal} {AIChE J.}\ }\textbf {\bibinfo {volume} {32}},\ \bibinfo
  {pages} {657} (\bibinfo {year} {1986})}\BibitemShut {NoStop}%
\bibitem [{\citenamefont {Entov}\ and\ \citenamefont
  {Hinch}(1997)}]{Entov1997}%
  \BibitemOpen
  \bibfield  {author} {\bibinfo {author} {\bibfnamefont {V.~M.}\ \bibnamefont
  {Entov}}\ and\ \bibinfo {author} {\bibfnamefont {E.~J.}\ \bibnamefont
  {Hinch}},\ }\bibfield  {title} {\bibinfo {title} {Effect of a spectrum of
  relaxation times on the capillary thinning of a filament of elastic liquid},\
  }\href {https://doi.org/10.1016/S0377-0257(97)00022-0} {\bibfield  {journal}
  {\bibinfo  {journal} {J. Non-Newtonian Fluid Mech.}\ }\textbf {\bibinfo
  {volume} {72}},\ \bibinfo {pages} {31} (\bibinfo {year} {1997})}\BibitemShut
  {NoStop}%
\bibitem [{\citenamefont {Clasen}\ \emph {et~al.}(2006)\citenamefont {Clasen},
  \citenamefont {Eggers}, \citenamefont {Fontelos}, \citenamefont {Li},\ and\
  \citenamefont {McKinley}}]{Clasen2006}%
  \BibitemOpen
  \bibfield  {author} {\bibinfo {author} {\bibfnamefont {C.}~\bibnamefont
  {Clasen}}, \bibinfo {author} {\bibfnamefont {J.}~\bibnamefont {Eggers}},
  \bibinfo {author} {\bibfnamefont {M.~A.}\ \bibnamefont {Fontelos}}, \bibinfo
  {author} {\bibfnamefont {J.}~\bibnamefont {Li}},\ and\ \bibinfo {author}
  {\bibfnamefont {G.~H.}\ \bibnamefont {McKinley}},\ }\bibfield  {title}
  {\bibinfo {title} {The beads-on-string structure of viscoelastic threads},\
  }\href {https://doi.org/10.1017/S0022112006009633} {\bibfield  {journal}
  {\bibinfo  {journal} {J. Fluid Mech.}\ }\textbf {\bibinfo {volume} {556}},\
  \bibinfo {pages} {283} (\bibinfo {year} {2006})}\BibitemShut {NoStop}%
\bibitem [{\citenamefont {Bhat}\ \emph {et~al.}(2010)\citenamefont {Bhat},
  \citenamefont {Appathurai}, \citenamefont {Harris}, \citenamefont {Pasquali},
  \citenamefont {McKinley},\ and\ \citenamefont {Basaran}}]{Bhat2010}%
  \BibitemOpen
  \bibfield  {author} {\bibinfo {author} {\bibfnamefont {P.~P.}\ \bibnamefont
  {Bhat}}, \bibinfo {author} {\bibfnamefont {S.}~\bibnamefont {Appathurai}},
  \bibinfo {author} {\bibfnamefont {M.~T.}\ \bibnamefont {Harris}}, \bibinfo
  {author} {\bibfnamefont {M.}~\bibnamefont {Pasquali}}, \bibinfo {author}
  {\bibfnamefont {G.~H.}\ \bibnamefont {McKinley}},\ and\ \bibinfo {author}
  {\bibfnamefont {O.~A.}\ \bibnamefont {Basaran}},\ }\bibfield  {title}
  {\bibinfo {title} {Formation of beads-on-a-string structures during break-up
  of viscoelastic filaments},\ }\href {https://doi.org/10.1038/nphys1682}
  {\bibfield  {journal} {\bibinfo  {journal} {Nat. Phys.}\ }\textbf {\bibinfo
  {volume} {6}},\ \bibinfo {pages} {625} (\bibinfo {year} {2010})}\BibitemShut
  {NoStop}%
\bibitem [{\citenamefont {Dinic}\ and\ \citenamefont
  {Sharma}(2019)}]{Dinic2019}%
  \BibitemOpen
  \bibfield  {author} {\bibinfo {author} {\bibfnamefont {J.}~\bibnamefont
  {Dinic}}\ and\ \bibinfo {author} {\bibfnamefont {V.}~\bibnamefont {Sharma}},\
  }\bibfield  {title} {\bibinfo {title} {Macromolecular relaxation, strain, and
  extensibility determine elastocapillary thinning and extensional viscosity of
  polymer solutions},\ }\href {https://doi.org/10.1073/pnas.1820277116}
  {\bibfield  {journal} {\bibinfo  {journal} {Proc. Natl. Acad. Sci. U.S.A.}\
  }\textbf {\bibinfo {volume} {116}},\ \bibinfo {pages} {8766} (\bibinfo {year}
  {2019})}\BibitemShut {NoStop}%
\bibitem [{\citenamefont {Keshavarz}\ \emph {et~al.}(2016)\citenamefont
  {Keshavarz}, \citenamefont {Houze}, \citenamefont {Moore}, \citenamefont
  {Koerner},\ and\ \citenamefont {McKinley}}]{Keshavarz2016}%
  \BibitemOpen
  \bibfield  {author} {\bibinfo {author} {\bibfnamefont {B.}~\bibnamefont
  {Keshavarz}}, \bibinfo {author} {\bibfnamefont {E.~C.}\ \bibnamefont
  {Houze}}, \bibinfo {author} {\bibfnamefont {J.~R.}\ \bibnamefont {Moore}},
  \bibinfo {author} {\bibfnamefont {M.~R.}\ \bibnamefont {Koerner}},\ and\
  \bibinfo {author} {\bibfnamefont {G.~H.}\ \bibnamefont {McKinley}},\
  }\bibfield  {title} {\bibinfo {title} {Ligament mediated fragmentation of
  viscoelastic liquids},\ }\href
  {https://doi.org/10.1103/PhysRevLett.117.154502} {\bibfield  {journal}
  {\bibinfo  {journal} {Phys. Rev. Lett.}\ }\textbf {\bibinfo {volume} {117}},\
  \bibinfo {pages} {154502} (\bibinfo {year} {2016})}\BibitemShut {NoStop}%
\bibitem [{\citenamefont {Wagner}\ \emph {et~al.}(2015)\citenamefont {Wagner},
  \citenamefont {Bourouiba},\ and\ \citenamefont {McKinley}}]{Wagner2015}%
  \BibitemOpen
  \bibfield  {author} {\bibinfo {author} {\bibfnamefont {C.}~\bibnamefont
  {Wagner}}, \bibinfo {author} {\bibfnamefont {L.}~\bibnamefont {Bourouiba}},\
  and\ \bibinfo {author} {\bibfnamefont {G.~H.}\ \bibnamefont {McKinley}},\
  }\bibfield  {title} {\bibinfo {title} {An analytic solution for capillary
  thinning and breakup of {FENE-P} fluids},\ }\href
  {https://doi.org/10.1016/j.jnnfm.2015.01.011} {\bibfield  {journal} {\bibinfo
   {journal} {J. Non-Newtonian Fluid Mech.}\ }\textbf {\bibinfo {volume}
  {218}},\ \bibinfo {pages} {53} (\bibinfo {year} {2015})}\BibitemShut
  {NoStop}%
\bibitem [{\citenamefont {Hu}\ \emph {et~al.}(2025)\citenamefont {Hu},
  \citenamefont {Hwang}, \citenamefont {Ruangkriengsin},\ and\ \citenamefont
  {Stone}}]{Hu2025}%
  \BibitemOpen
  \bibfield  {author} {\bibinfo {author} {\bibfnamefont {N.}~\bibnamefont
  {Hu}}, \bibinfo {author} {\bibfnamefont {J.}~\bibnamefont {Hwang}}, \bibinfo
  {author} {\bibfnamefont {T.}~\bibnamefont {Ruangkriengsin}},\ and\ \bibinfo
  {author} {\bibfnamefont {H.~A.}\ \bibnamefont {Stone}},\ }\bibfield  {title}
  {\bibinfo {title} {Revealing actual viscoelastic relaxation times in
  capillary breakup},\ }\href {https://doi.org/10.1103/2jz7-4w4k} {\bibfield
  {journal} {\bibinfo  {journal} {Phys. Rev. Lett.}\ }\textbf {\bibinfo
  {volume} {135}},\ \bibinfo {pages} {048201} (\bibinfo {year}
  {2025})}\BibitemShut {NoStop}%
\bibitem [{\citenamefont {Koshy}\ \emph {et~al.}(1988)\citenamefont {Koshy},
  \citenamefont {Das}, \citenamefont {Kumar},\ and\ \citenamefont
  {Gandhi}}]{Koshy1988}%
  \BibitemOpen
  \bibfield  {author} {\bibinfo {author} {\bibfnamefont {A.}~\bibnamefont
  {Koshy}}, \bibinfo {author} {\bibfnamefont {T.~R.}\ \bibnamefont {Das}},
  \bibinfo {author} {\bibfnamefont {R.}~\bibnamefont {Kumar}},\ and\ \bibinfo
  {author} {\bibfnamefont {K.~S.}\ \bibnamefont {Gandhi}},\ }\bibfield  {title}
  {\bibinfo {title} {Breakage of viscoelastic drops in turbulent stirred
  dispersions},\ }\href {https://doi.org/10.1016/0009-2509(88)80006-X}
  {\bibfield  {journal} {\bibinfo  {journal} {Chem. Eng. Sci.}\ }\textbf
  {\bibinfo {volume} {43}},\ \bibinfo {pages} {2625} (\bibinfo {year}
  {1988})}\BibitemShut {NoStop}%
\bibitem [{\citenamefont {Malipeddi}\ \emph {et~al.}(2023)\citenamefont
  {Malipeddi}, \citenamefont {Tarafder},\ and\ \citenamefont
  {Sarkar}}]{Malipeddi2023}%
  \BibitemOpen
  \bibfield  {author} {\bibinfo {author} {\bibfnamefont {A.~R.}\ \bibnamefont
  {Malipeddi}}, \bibinfo {author} {\bibfnamefont {A.}~\bibnamefont
  {Tarafder}},\ and\ \bibinfo {author} {\bibfnamefont {K.}~\bibnamefont
  {Sarkar}},\ }\bibfield  {title} {\bibinfo {title} {Deformation and breakup of
  a viscoelastic drop in time-dependent extensional flows with finite
  inertia},\ }\href {https://doi.org/10.1016/j.jnnfm.2023.105108} {\bibfield
  {journal} {\bibinfo  {journal} {J. Non-Newtonian Fluid Mech.}\ }\textbf
  {\bibinfo {volume} {321}},\ \bibinfo {pages} {105108} (\bibinfo {year}
  {2023})}\BibitemShut {NoStop}%
\bibitem [{\citenamefont {Gupta}\ and\ \citenamefont
  {Sbragaglia}(2014)}]{Gupta2014}%
  \BibitemOpen
  \bibfield  {author} {\bibinfo {author} {\bibfnamefont {A.}~\bibnamefont
  {Gupta}}\ and\ \bibinfo {author} {\bibfnamefont {M.}~\bibnamefont
  {Sbragaglia}},\ }\bibfield  {title} {\bibinfo {title} {Deformation and
  breakup of viscoelastic droplets in confined shear flow},\ }\href
  {https://doi.org/10.1103/PhysRevE.90.023305} {\bibfield  {journal} {\bibinfo
  {journal} {Phys. Rev. E}\ }\textbf {\bibinfo {volume} {90}},\ \bibinfo
  {pages} {023305} (\bibinfo {year} {2014})}\BibitemShut {NoStop}%
\bibitem [{\citenamefont {Yue}\ \emph {et~al.}(2004)\citenamefont {Yue},
  \citenamefont {Feng}, \citenamefont {Liu},\ and\ \citenamefont
  {Shen}}]{Yue2004}%
  \BibitemOpen
  \bibfield  {author} {\bibinfo {author} {\bibfnamefont {P.}~\bibnamefont
  {Yue}}, \bibinfo {author} {\bibfnamefont {J.~J.}\ \bibnamefont {Feng}},
  \bibinfo {author} {\bibfnamefont {C.}~\bibnamefont {Liu}},\ and\ \bibinfo
  {author} {\bibfnamefont {J.}~\bibnamefont {Shen}},\ }\bibfield  {title}
  {\bibinfo {title} {A diffuse-interface method for simulating two-phase flows
  of complex fluids},\ }\href {https://doi.org/10.1017/S0022112004000370}
  {\bibfield  {journal} {\bibinfo  {journal} {J. Fluid Mech.}\ }\textbf
  {\bibinfo {volume} {515}},\ \bibinfo {pages} {293} (\bibinfo {year}
  {2004})}\BibitemShut {NoStop}%
\bibitem [{\citenamefont {Soligo}\ \emph {et~al.}(2019)\citenamefont {Soligo},
  \citenamefont {Roccon},\ and\ \citenamefont {Soldati}}]{Soligo2019}%
  \BibitemOpen
  \bibfield  {author} {\bibinfo {author} {\bibfnamefont {G.}~\bibnamefont
  {Soligo}}, \bibinfo {author} {\bibfnamefont {A.}~\bibnamefont {Roccon}},\
  and\ \bibinfo {author} {\bibfnamefont {A.}~\bibnamefont {Soldati}},\
  }\bibfield  {title} {\bibinfo {title} {Mass-conservation-improved phase field
  methods for turbulent multiphase flow simulation},\ }\href
  {https://doi.org/10.1007/s00707-018-2304-2} {\bibfield  {journal} {\bibinfo
  {journal} {Acta Mech.}\ }\textbf {\bibinfo {volume} {230}},\ \bibinfo {pages}
  {683} (\bibinfo {year} {2019})}\BibitemShut {NoStop}%
\bibitem [{\citenamefont {Peng}\ \emph {et~al.}(2026)\citenamefont {Peng},
  \citenamefont {Li}, \citenamefont {Zhang}, \citenamefont {Wang},\ and\
  \citenamefont {Wu}}]{Peng2026}%
  \BibitemOpen
  \bibfield  {author} {\bibinfo {author} {\bibfnamefont {C.}~\bibnamefont
  {Peng}}, \bibinfo {author} {\bibfnamefont {X.}~\bibnamefont {Li}}, \bibinfo
  {author} {\bibfnamefont {C.}~\bibnamefont {Zhang}}, \bibinfo {author}
  {\bibfnamefont {L.-P.}\ \bibnamefont {Wang}},\ and\ \bibinfo {author}
  {\bibfnamefont {X.}~\bibnamefont {Wu}},\ }\bibfield  {title} {\bibinfo
  {title} {An effective correction method for droplet volume conservation in
  direct numerical simulation of droplet-laden turbulence},\ }\href
  {https://doi.org/10.1016/j.ijmultiphaseflow.2026.105813} {\bibfield
  {journal} {\bibinfo  {journal} {Int. J. Multiph. Flow}\ }\textbf {\bibinfo
  {volume} {202}},\ \bibinfo {pages} {105813} (\bibinfo {year}
  {2026})}\BibitemShut {NoStop}%
\bibitem [{\citenamefont {Peterlin}(1966)}]{Peterlin1966}%
  \BibitemOpen
  \bibfield  {author} {\bibinfo {author} {\bibfnamefont {A.}~\bibnamefont
  {Peterlin}},\ }\bibfield  {title} {\bibinfo {title} {Hydrodynamics of
  macromolecules in a velocity field with longitudinal gradient},\ }\href
  {https://doi.org/10.1002/pol.1966.110040411} {\bibfield  {journal} {\bibinfo
  {journal} {J. Polym. Sci., Part B: Polym. Lett.}\ }\textbf {\bibinfo {volume}
  {4}},\ \bibinfo {pages} {287} (\bibinfo {year} {1966})}\BibitemShut {NoStop}%
\bibitem [{\citenamefont {Warner}(1972)}]{Warner1972}%
  \BibitemOpen
  \bibfield  {author} {\bibinfo {author} {\bibfnamefont {H.~R.}\ \bibnamefont
  {Warner}, \bibfnamefont {Jr.}},\ }\bibfield  {title} {\bibinfo {title}
  {Kinetic theory and rheology of dilute suspensions of finitely extendible
  dumbbells},\ }\href {https://doi.org/10.1021/i160043a017} {\bibfield
  {journal} {\bibinfo  {journal} {Ind. Eng. Chem. Fundam.}\ }\textbf {\bibinfo
  {volume} {11}},\ \bibinfo {pages} {379} (\bibinfo {year} {1972})}\BibitemShut
  {NoStop}%
\bibitem [{\citenamefont {Oono}\ and\ \citenamefont {Puri}(1988)}]{Oono1988}%
  \BibitemOpen
  \bibfield  {author} {\bibinfo {author} {\bibfnamefont {Y.}~\bibnamefont
  {Oono}}\ and\ \bibinfo {author} {\bibfnamefont {S.}~\bibnamefont {Puri}},\
  }\bibfield  {title} {\bibinfo {title} {Study of phase-separation dynamics by
  use of cell dynamical systems. {I}. {Modeling}},\ }\href
  {https://doi.org/10.1103/PhysRevA.38.434} {\bibfield  {journal} {\bibinfo
  {journal} {Phys. Rev. A}\ }\textbf {\bibinfo {volume} {38}},\ \bibinfo
  {pages} {434} (\bibinfo {year} {1988})}\BibitemShut {NoStop}%
\bibitem [{\citenamefont {Blowey}\ and\ \citenamefont
  {Elliott}(1991)}]{Blowey1991}%
  \BibitemOpen
  \bibfield  {author} {\bibinfo {author} {\bibfnamefont {J.~F.}\ \bibnamefont
  {Blowey}}\ and\ \bibinfo {author} {\bibfnamefont {C.~M.}\ \bibnamefont
  {Elliott}},\ }\bibfield  {title} {\bibinfo {title} {The {Cahn--Hilliard}
  gradient theory for phase separation with non-smooth free energy. {Part I}:
  Mathematical analysis},\ }\href {https://doi.org/10.1017/S095679250000053X}
  {\bibfield  {journal} {\bibinfo  {journal} {Eur. J. Appl. Math.}\ }\textbf
  {\bibinfo {volume} {2}},\ \bibinfo {pages} {233} (\bibinfo {year}
  {1991})}\BibitemShut {NoStop}%
\bibitem [{\citenamefont {Marko}\ and\ \citenamefont
  {Siggia}(1995)}]{Marko1995}%
  \BibitemOpen
  \bibfield  {author} {\bibinfo {author} {\bibfnamefont {J.~F.}\ \bibnamefont
  {Marko}}\ and\ \bibinfo {author} {\bibfnamefont {E.~D.}\ \bibnamefont
  {Siggia}},\ }\bibfield  {title} {\bibinfo {title} {Stretching {DNA}},\ }\href
  {https://doi.org/10.1021/ma00130a008} {\bibfield  {journal} {\bibinfo
  {journal} {Macromolecules}\ }\textbf {\bibinfo {volume} {28}},\ \bibinfo
  {pages} {8759} (\bibinfo {year} {1995})}\BibitemShut {NoStop}%
\bibitem [{SM()}]{SM}%
  \BibitemOpen
  \bibinfo {note} {See Supplemental Material at [URL will be inserted by
  publisher] for exact profiles, entropic-spring and Brownian-dynamics checks,
  transition brackets, polymer energy budgets, grid and off-center controls,
  and laboratory designs.}\BibitemShut {Stop}%
\bibitem [{\citenamefont {de~Gennes}(1974)}]{deGennes1974}%
  \BibitemOpen
  \bibfield  {author} {\bibinfo {author} {\bibfnamefont {P.~G.}\ \bibnamefont
  {de~Gennes}},\ }\bibfield  {title} {\bibinfo {title} {Coil-stretch transition
  of dilute flexible polymers under ultrahigh velocity gradients},\ }\href
  {https://doi.org/10.1063/1.1681010} {\bibfield  {journal} {\bibinfo
  {journal} {J. Chem. Phys.}\ }\textbf {\bibinfo {volume} {60}},\ \bibinfo
  {pages} {5030} (\bibinfo {year} {1974})}\BibitemShut {NoStop}%
\bibitem [{\citenamefont {Perlekar}\ \emph {et~al.}(2006)\citenamefont
  {Perlekar}, \citenamefont {Mitra},\ and\ \citenamefont
  {Pandit}}]{Perlekar2006}%
  \BibitemOpen
  \bibfield  {author} {\bibinfo {author} {\bibfnamefont {P.}~\bibnamefont
  {Perlekar}}, \bibinfo {author} {\bibfnamefont {D.}~\bibnamefont {Mitra}},\
  and\ \bibinfo {author} {\bibfnamefont {R.}~\bibnamefont {Pandit}},\
  }\bibfield  {title} {\bibinfo {title} {Manifestations of drag reduction by
  polymer additives in decaying, homogeneous, isotropic turbulence},\ }\href
  {https://doi.org/10.1103/PhysRevLett.97.264501} {\bibfield  {journal}
  {\bibinfo  {journal} {Phys. Rev. Lett.}\ }\textbf {\bibinfo {volume} {97}},\
  \bibinfo {pages} {264501} (\bibinfo {year} {2006})}\BibitemShut {NoStop}%
\bibitem [{\citenamefont {Dubief}\ \emph {et~al.}(2013)\citenamefont {Dubief},
  \citenamefont {Terrapon},\ and\ \citenamefont {Soria}}]{Dubief2013}%
  \BibitemOpen
  \bibfield  {author} {\bibinfo {author} {\bibfnamefont {Y.}~\bibnamefont
  {Dubief}}, \bibinfo {author} {\bibfnamefont {V.~E.}\ \bibnamefont
  {Terrapon}},\ and\ \bibinfo {author} {\bibfnamefont {J.}~\bibnamefont
  {Soria}},\ }\bibfield  {title} {\bibinfo {title} {On the mechanism of
  elasto-inertial turbulence},\ }\href {https://doi.org/10.1063/1.4820142}
  {\bibfield  {journal} {\bibinfo  {journal} {Phys. Fluids}\ }\textbf {\bibinfo
  {volume} {25}},\ \bibinfo {pages} {110817} (\bibinfo {year}
  {2013})}\BibitemShut {NoStop}%
\bibitem [{\citenamefont {Valente}\ \emph {et~al.}(2014)\citenamefont
  {Valente}, \citenamefont {da~Silva},\ and\ \citenamefont
  {Pinho}}]{Valente2014}%
  \BibitemOpen
  \bibfield  {author} {\bibinfo {author} {\bibfnamefont {P.~C.}\ \bibnamefont
  {Valente}}, \bibinfo {author} {\bibfnamefont {C.~B.}\ \bibnamefont
  {da~Silva}},\ and\ \bibinfo {author} {\bibfnamefont {F.~T.}\ \bibnamefont
  {Pinho}},\ }\bibfield  {title} {\bibinfo {title} {The effect of
  viscoelasticity on the turbulent kinetic energy cascade},\ }\href
  {https://doi.org/10.1017/jfm.2014.585} {\bibfield  {journal} {\bibinfo
  {journal} {J. Fluid Mech.}\ }\textbf {\bibinfo {volume} {760}},\ \bibinfo
  {pages} {39} (\bibinfo {year} {2014})}\BibitemShut {NoStop}%
\bibitem [{\citenamefont {Rosti}\ \emph {et~al.}(2023)\citenamefont {Rosti},
  \citenamefont {Perlekar},\ and\ \citenamefont {Mitra}}]{Rosti2023}%
  \BibitemOpen
  \bibfield  {author} {\bibinfo {author} {\bibfnamefont {M.~E.}\ \bibnamefont
  {Rosti}}, \bibinfo {author} {\bibfnamefont {P.}~\bibnamefont {Perlekar}},\
  and\ \bibinfo {author} {\bibfnamefont {D.}~\bibnamefont {Mitra}},\ }\bibfield
   {title} {\bibinfo {title} {Large is different: Nonmonotonic behavior of
  elastic range scaling in polymeric turbulence at large {Reynolds} and
  {Deborah} numbers},\ }\href {https://doi.org/10.1126/sciadv.add3831}
  {\bibfield  {journal} {\bibinfo  {journal} {Sci. Adv.}\ }\textbf {\bibinfo
  {volume} {9}},\ \bibinfo {pages} {eadd3831} (\bibinfo {year}
  {2023})}\BibitemShut {NoStop}%
\bibitem [{\citenamefont {Garg}\ and\ \citenamefont {Rosti}(2025)}]{Garg2025}%
  \BibitemOpen
  \bibfield  {author} {\bibinfo {author} {\bibfnamefont {P.}~\bibnamefont
  {Garg}}\ and\ \bibinfo {author} {\bibfnamefont {M.~E.}\ \bibnamefont
  {Rosti}},\ }\bibfield  {title} {\bibinfo {title} {Elastic turbulence hides in
  the small scales of inertial polymeric turbulence},\ }\href
  {https://doi.org/10.1103/pbtf-rn7d} {\bibfield  {journal} {\bibinfo
  {journal} {Phys. Rev. Lett.}\ }\textbf {\bibinfo {volume} {135}},\ \bibinfo
  {pages} {074001} (\bibinfo {year} {2025})}\BibitemShut {NoStop}%
\bibitem [{\citenamefont {Olivieri}\ \emph {et~al.}(2020)\citenamefont
  {Olivieri}, \citenamefont {Brandt}, \citenamefont {Rosti},\ and\
  \citenamefont {Mazzino}}]{Olivieri2020}%
  \BibitemOpen
  \bibfield  {author} {\bibinfo {author} {\bibfnamefont {S.}~\bibnamefont
  {Olivieri}}, \bibinfo {author} {\bibfnamefont {L.}~\bibnamefont {Brandt}},
  \bibinfo {author} {\bibfnamefont {M.~E.}\ \bibnamefont {Rosti}},\ and\
  \bibinfo {author} {\bibfnamefont {A.}~\bibnamefont {Mazzino}},\ }\bibfield
  {title} {\bibinfo {title} {Dispersed fibers change the classical energy
  budget of turbulence via nonlocal transfer},\ }\href
  {https://doi.org/10.1103/PhysRevLett.125.114501} {\bibfield  {journal}
  {\bibinfo  {journal} {Phys. Rev. Lett.}\ }\textbf {\bibinfo {volume} {125}},\
  \bibinfo {pages} {114501} (\bibinfo {year} {2020})}\BibitemShut {NoStop}%
\bibitem [{\citenamefont {Sato}\ \emph {et~al.}(1984)\citenamefont {Sato},
  \citenamefont {Norisuye},\ and\ \citenamefont {Fujita}}]{Sato1984}%
  \BibitemOpen
  \bibfield  {author} {\bibinfo {author} {\bibfnamefont {T.}~\bibnamefont
  {Sato}}, \bibinfo {author} {\bibfnamefont {T.}~\bibnamefont {Norisuye}},\
  and\ \bibinfo {author} {\bibfnamefont {H.}~\bibnamefont {Fujita}},\
  }\bibfield  {title} {\bibinfo {title} {Double-stranded helix of xanthan:
  Dimensional and hydrodynamic properties in 0.1 {M} aqueous sodium chloride},\
  }\href {https://doi.org/10.1021/ma00142a043} {\bibfield  {journal} {\bibinfo
  {journal} {Macromolecules}\ }\textbf {\bibinfo {volume} {17}},\ \bibinfo
  {pages} {2696} (\bibinfo {year} {1984})}\BibitemShut {NoStop}%
\bibitem [{\citenamefont {Chakrabarti}\ \emph {et~al.}(2020)\citenamefont
  {Chakrabarti}, \citenamefont {Liu}, \citenamefont {LaGrone}, \citenamefont
  {Cortez}, \citenamefont {Fauci}, \citenamefont {du~Roure}, \citenamefont
  {Saintillan},\ and\ \citenamefont {Lindner}}]{Chakrabarti2020}%
  \BibitemOpen
  \bibfield  {author} {\bibinfo {author} {\bibfnamefont {B.}~\bibnamefont
  {Chakrabarti}}, \bibinfo {author} {\bibfnamefont {Y.}~\bibnamefont {Liu}},
  \bibinfo {author} {\bibfnamefont {J.}~\bibnamefont {LaGrone}}, \bibinfo
  {author} {\bibfnamefont {R.}~\bibnamefont {Cortez}}, \bibinfo {author}
  {\bibfnamefont {L.}~\bibnamefont {Fauci}}, \bibinfo {author} {\bibfnamefont
  {O.}~\bibnamefont {du~Roure}}, \bibinfo {author} {\bibfnamefont
  {D.}~\bibnamefont {Saintillan}},\ and\ \bibinfo {author} {\bibfnamefont
  {A.}~\bibnamefont {Lindner}},\ }\bibfield  {title} {\bibinfo {title}
  {Flexible filaments buckle into helicoidal shapes in strong compressional
  flows},\ }\href {https://doi.org/10.1038/s41567-020-0843-7} {\bibfield
  {journal} {\bibinfo  {journal} {Nat. Phys.}\ }\textbf {\bibinfo {volume}
  {16}},\ \bibinfo {pages} {689} (\bibinfo {year} {2020})}\BibitemShut
  {NoStop}%
\bibitem [{\citenamefont {Kamrin}\ \emph {et~al.}(2012)\citenamefont {Kamrin},
  \citenamefont {Rycroft},\ and\ \citenamefont {Nave}}]{Kamrin2012}%
  \BibitemOpen
  \bibfield  {author} {\bibinfo {author} {\bibfnamefont {K.}~\bibnamefont
  {Kamrin}}, \bibinfo {author} {\bibfnamefont {C.~H.}\ \bibnamefont
  {Rycroft}},\ and\ \bibinfo {author} {\bibfnamefont {J.-C.}\ \bibnamefont
  {Nave}},\ }\bibfield  {title} {\bibinfo {title} {Reference map technique for
  finite-strain elasticity and fluid--solid interaction},\ }\href
  {https://doi.org/10.1016/j.jmps.2012.06.004} {\bibfield  {journal} {\bibinfo
  {journal} {J. Mech. Phys. Solids}\ }\textbf {\bibinfo {volume} {60}},\
  \bibinfo {pages} {1952} (\bibinfo {year} {2012})}\BibitemShut {NoStop}%
\bibitem [{\citenamefont {Rycroft}\ \emph {et~al.}(2020)\citenamefont
  {Rycroft}, \citenamefont {Wu}, \citenamefont {Yu},\ and\ \citenamefont
  {Kamrin}}]{Rycroft2020}%
  \BibitemOpen
  \bibfield  {author} {\bibinfo {author} {\bibfnamefont {C.~H.}\ \bibnamefont
  {Rycroft}}, \bibinfo {author} {\bibfnamefont {C.-H.}\ \bibnamefont {Wu}},
  \bibinfo {author} {\bibfnamefont {Y.}~\bibnamefont {Yu}},\ and\ \bibinfo
  {author} {\bibfnamefont {K.}~\bibnamefont {Kamrin}},\ }\bibfield  {title}
  {\bibinfo {title} {Reference map technique for incompressible
  fluid--structure interaction},\ }\href {https://doi.org/10.1017/jfm.2020.353}
  {\bibfield  {journal} {\bibinfo  {journal} {J. Fluid Mech.}\ }\textbf
  {\bibinfo {volume} {898}},\ \bibinfo {pages} {A9} (\bibinfo {year}
  {2020})}\BibitemShut {NoStop}%
\end{thebibliography}%

\section*{End Matter}

\setcounter{equation}{0}
\renewcommand{\theequation}{A\arabic{equation}}
\renewcommand{\theHequation}{A\arabic{equation}}

\emph{Appendix A: Governing continuum equations and thin Bessel threads.}---Interfacial energy follows $\mathcal{F}_{\mathrm{DO}}[\phi] = \int_\Omega \frac{2\sigma}{\pi}[\frac{\epsilon}{2}|\nabla\phi|^2 + \frac{1-\phi^2}{2\epsilon} + I_{[-1,1]}(\phi)]\,\mathrm{d}\bm{x}$ ($I_{[-1,1]}=0$ on $|\phi|\le 1$, $+\infty$ otherwise). Phase transport $\partial_t\phi + \bm{u}\cdot\nabla\phi = \nabla\cdot(\bm{M}_\perp\nabla\mu_\phi)$ with $\mu_\phi \in -(2\sigma/\pi)(\epsilon\Delta\phi + \phi/\epsilon) + \partial I_{[-1,1]}(\phi)$ couples to momentum and FENE-P transport,
\begin{align}
\rho(\phi)\,\mathrm{D}_t\bm{u} &= -\nabla p + \nabla\cdot(2\eta_s\bm{D} + \bm{\tau}_p) + \bm{f}_{\mathrm{cap}} + \bm{f}_{\mathrm{ext}}, \nonumber\\
\stackrel{\nabla}{\bm{C}} &= -\frac{1}{\lambda_p(\phi)}\bigl[f(\mathrm{tr}\,\bm{C})\bm{C} - \bm{I}\bigr],
\label{eq:em_gov}
\end{align}
where $\mathrm{D}_t := \partial_t + \bm{u}\cdot\nabla$, $\bm{D} = \frac{1}{2}(\nabla\bm{u}+\nabla\bm{u}^\top)$, $\stackrel{\nabla}{\bm{C}} := \mathrm{D}_t\bm{C}-(\nabla\bm{u})\bm{C}-\bm{C}(\nabla\bm{u})^\top$, $\bm{f}_{\mathrm{cap}}=-\phi\nabla\mu_\phi$, $\bm{f}_{\mathrm{ext}}$ is external forcing, and $G_p(\phi),\lambda_p(\phi)$ ramp smoothly across $s=\frac{1}{2}(1+\phi)$ from $G_p\equiv 0$ ($s\le s_{\mathrm{th}}$) to $(G_{p0},\lambda_{p0})$~\cite{SM}. Minimizing $\mathcal{F}_{\mathrm{DO}}[\phi]$ at fixed volume gives $\phi(r)\equiv -1$ outside a compact shell and a $\phi=+1$ core for $R_0 > \frac{1}{2}\xi_1\epsilon \simeq 2.247\,\epsilon$ ($\tan\xi_1=\xi_1$, $R_{\mathrm{mass}}\gtrsim 2.530\,\epsilon$); for $\delta:=\epsilon/R_0 \ll 1$, $R_{\mathrm{mass}}/R_0 = 1 + \frac{\pi^2(12-\pi^2)}{48}\delta^4 + \mathcal{O}(\delta^6)$ and $2\mu_{\mathrm{eq}}^{\mathrm{3D}} = (2\sigma/R_0)[1 - \frac{\pi^2}{12}\delta^6 + \mathcal{O}(\delta^8)]$, whereas constant-mobility quartic Cahn--Hilliard ($\mathrm{Cn}_L=0.072$, $\mathrm{Pe}_L=610$) dissolves all $12$ ($\phi>0$) cores on $96^3$ and loses $69.8\%$ core volume on $256^3$ ($\mathrm{Cn}_L=0.053$).

\begin{figure}[t]
\centering
\includegraphics[width=0.98\columnwidth]{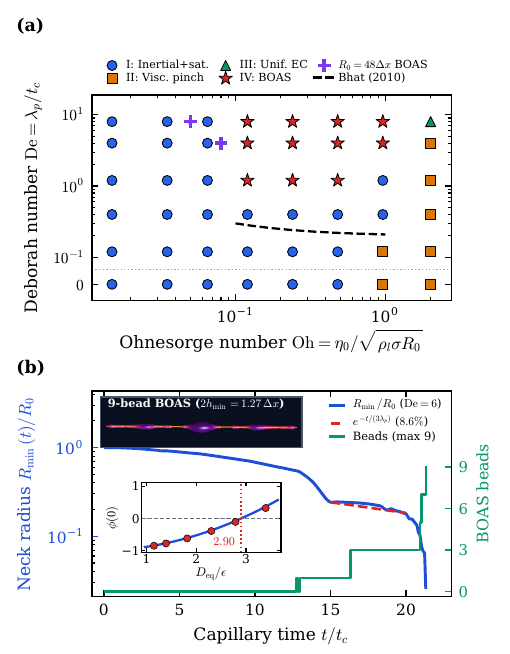}
\caption{Axisymmetric capillary-thinning benchmarks and cylindrical Bessel profile. (a)~Simulated $(\mathrm{Oh},\mathrm{De})$ map ($48$ runs at $50:1$ density ratio plus multibead runs at $R_0=48\,\Delta x$; bottom: $\mathrm{De}=0$) against $\mathrm{De}\,\mathrm{Oh}=0.2(\mathrm{Oh}+0.05)$ on $0.1\le\mathrm{Oh}\le 1$~\cite{Bhat2010}. (b)~Unseeded BOAS cascade ($192\times 768$, $\mathrm{De}=6$, $\mathrm{Oh}_s=0.015$) tracking $e^{-t/(3\lambda_p)}$ ($8.6\%$ slope difference on $15\le t/t_c\le 20$) to nine beads (top inset: revolved filament colored by $\mathrm{tr}\,\bm{C}$ at $21.3\,t_c$; bottom inset: 3D $\phi(0)$ versus Eq.~\eqref{eq:em_bessel}).}
\label{fig:em_bench}
\end{figure}

\begin{table}[t]
\centering
\caption{Protocols, resolutions, and parameter ranges~\cite{SM}.}
\label{tab:protocols}
\scriptsize
\renewcommand{\arraystretch}{1.06}
\begin{ruledtabular}
\begin{tabular}{lcccc}
Protocol & Grid ($D_0/\Delta x$) & $\mathrm{Re}$ & $\mathrm{Ec},\,\mathrm{Wi}$ & $\mathrm{We}\,(\mathrm{We}_L);\;b$ \\
\colrule
Thinning & \begin{tabular}{@{}c@{}}$96{\times}288\,(21)$\\$192{\times}768\,(48)$\end{tabular} & $0.5\text{--}67$ & $\mathrm{De}\le 8$ & $\text{--};\;16\text{--}{2{\times}10^4}$ \\
\addlinespace[1pt]
Eddy & \begin{tabular}{@{}c@{}}$104{\times}40^2\,(10)$\\$208{\times}80^2\,(20)$\end{tabular} & $125\text{--}538$ & \begin{tabular}{@{}c@{}}$0.073\text{--}0.29$\\$0\text{--}200$\end{tabular} & $2\text{--}37;\;16\text{--}{2{\times}10^4}$ \\
\addlinespace[1pt]
Emul.\ A & $96^3\,(16,7.8)$ & $325\text{--}369$ & $0.22,\,120$ & $14,18;\;16\text{--}256$ \\
Emul.\ B & $256^3\,(31.2,10.5)$ & $250$ & $1.60,\,8.5/120$ & $176;\;100$ \\
\end{tabular}
\end{ruledtabular}
\end{table}

For an axisymmetric 3D thread of mass-equivalent diameter $D_{\mathrm{eq}} < D_{\mathrm{det}}^{\mathrm{3D}} = \sqrt{2}\,D_{\mathrm{zero}}^{\mathrm{3D}} \simeq 4.106\,\epsilon$ ($\phi(0)<1$), stationarity $(\Delta_r + \epsilon^{-2})\phi = -\mu_\star\pi/(2\sigma\epsilon)$ with $\phi(r_w)=-1$ and $\phi'(r_w)=0$ locks support radius $r_w = j_{1,1}\epsilon \simeq 3.832\,\epsilon$ [$J_1(j_{1,1})=0$] and gives
\begin{equation}
\phi_{\mathrm{sub}}^{\mathrm{3D}}(r;D_{\mathrm{eq}}) = -1 + \frac{(D_{\mathrm{eq}}/D_{\mathrm{zero}}^{\mathrm{3D}})^2}{1 - J_0(j_{1,1})}\bigl[J_0(r/\epsilon) - J_0(j_{1,1})\bigr]
\label{eq:em_bessel}
\end{equation}
for $r\le j_{1,1}\epsilon$ ($\phi\equiv -1$ for $r>j_{1,1}\epsilon$), with $D_{\mathrm{zero}}^{\mathrm{3D}} \simeq 2.904\,\epsilon$ [Fig.~\ref{fig:em_bench}(b), bottom inset] and $\mu_\star(D_{\mathrm{eq}})\to 2\sigma/(\pi\epsilon)$ as $D_{\mathrm{eq}}\to 0^+$~\cite{SM}. Thus $\{\phi>0\}$ isolates bead swells, $\{\phi>-0.25\}$ marks polymer necks in 3D encounters ($s>0.375>s_{\mathrm{th}}=0.32$), and $\{\phi>-0.85\}$ tracks diffuse filaments to $D_{\mathrm{eq}}\simeq 0.387\,D_{\mathrm{zero}}^{\mathrm{3D}}$ ($1.86\,\Delta x$ on $256^3$, where $s_{\mathrm{th}}=0.15$ keeps $G_p>0$ for equilibrium $D_{\mathrm{eq}}\gtrsim 2.62\,\Delta x$). Interfacial mobility $\bm{M}_\perp = M_c\bm{P}_\perp$ pairs $M_c = (1-\phi^2)_+(M_0\epsilon + \beta_s\epsilon^2|\dot{\gamma}|)$ with normal projector
\begin{equation}
\bm{P}_\perp(\phi,\nabla\phi) = \frac{2\epsilon^2\,\nabla\phi\otimes\nabla\phi}{\epsilon^2|\nabla\phi|^2 + (1-\phi^2)_+ + \delta_{\mathrm{reg}}^2}
\label{eq:em_proj}
\end{equation}
($\delta_{\mathrm{reg}}^2=10^{-12}$) to curb tangential diffusion; Eulerian reference-map resets~\cite{Kamrin2012,Rycroft2020} preserve $\bm{C}$, $\bm{\tau}_p$, and $E_{\mathrm{poly}}$ to machine precision without clipping~\cite{SM}.

\emph{Appendix B: Capillary-thinning benchmarks.}---Without parameter tuning, the solver reproduces established capillary-thinning regimes (Fig.~\ref{fig:em_bench}). Across $48$ runs spanning $\mathrm{Oh}=\eta_0/\sqrt{\rho_l\sigma R_0}\in[0.015,2.0]$ ($\eta_0=\eta_s+\eta_{p0}$) and $\mathrm{De}=\lambda_p/t_c\in[0,8.0]$ plus $38$ multi-grid runs ($R_0\in\{24,36,48\}\,\Delta x$ up to $160\times 512$, and a $192\times 768$ cascade at $R_0=24\,\Delta x$), outcomes match Bhat \emph{et al.}~\cite{Bhat2010} on $0.1\le\mathrm{Oh}\le 1$ [Fig.~\ref{fig:em_bench}(a)] and resolve nine-bead cascades to $2h_{\min}=1.27\,\Delta x$ [Fig.~\ref{fig:em_bench}(b)]. On Clasen \emph{et al.}~\cite{Clasen2006} ($b=2\times 10^4$), refinement ($64\times 192$ to $160\times 480$) lowers the relative $L^2$ error of $R_{\min}/R_0$ from 1D FENE-P ($6.71\%\to 1.63\%\to 1.07\%\to 0.97\%$ on $t\le 3.56\,\lambda_p$; $0.74\%$ on $t\le 2.96\,\lambda_p$), and axisymmetric profiles agree with 1D solutions within $1.46\%\text{--}3.70\%$ across $b\in\{18,\allowbreak 45,\allowbreak 160,\allowbreak 2\times 10^4\}$~\cite{SM}.

\emph{Appendix C: Protocols, grid sensitivity, and homologous scaling.}---All runs maintain $\epsilon/\Delta x \in [0.9,2.24]$, $s_{\mathrm{th}}\in[0.15,0.32]$, $|\Delta M|/M_{\mathrm{init}} \le {7.5\times 10^{-14}}$, and zero spurious power at $\sigma=0$ (Table~\ref{tab:protocols};~\cite{SM}); in 3D encounters, arrest persists for off-center impacts up to $0.70\,R_0$~\cite{SM}. Refinement to $128\times 48^2$ and $156\times 60^2$ confirms arrest near $\mathrm{We}_{\mathrm{crit}}$ [$E_{\mathrm{poly}}(\tau_e)$ within $3.2\%\text{--}12.1\%$], while twofold refinement to $208\times 80^2$ ($D_0/\Delta x=20$) keeps matched-pulse $E_{\mathrm{poly}}(\tau_e)$ within $2.0\%\text{--}8.0\%$ and shutoff tension ratios at $3.4\text{--}3.8\times$ ($\epsilon/D_0\in\{0.056,0.112\}$), with the $b=16$ drop rebounding ($79\%\text{--}91\%$ $E_{\mathrm{poly}}$ release) while the $b=256$ filament drains. At $\mathrm{We}=19.5$ on $208\times 80^2$ ($\epsilon/D_0=0.056$, halved $c_{\mathrm{stab}}$), the $b=256$ drop pinches into three drops by $\tau_e+3.85\,\tau_{\mathrm{cap}}$ whereas the $b=16$ drop rebounds intact ($D_{\mathrm{neck}}/D_0=0.94$)~\cite{SM}. Along a homologous series of molecular weight $M_w$ and Flory exponent $\nu$ at fixed weight fraction $c$ ($G_{p0}\propto c/M_w$, $b\propto M_w^{2(1-\nu)}\gg 3$), $A\propto\mathrm{Ec}^{\alpha}$ ($\alpha\in[1/2,1]$) gives $\Delta\mathrm{We}_{\max}\propto M_w^{-\gamma}$ ($\gamma\in[\frac{3}{2}-\nu,\,2-\nu]$), competing with $\lambda_p\propto M_w^{3\nu}$ ($3\nu>\gamma$, $\nu\simeq 0.59$) to produce an optimal $M_w$ near $\Xi\sim 1$~\cite{SM}.

\onecolumngrid
\clearpage

\begin{center}
{\large\bfseries Supplemental Material for ``Transient Flows Reverse How Polymer Extensibility Controls Drop Breakup''}\\[6pt]
{\normalsize Yuan Yu,$^{1,2,*}$ Yaolong Yu,$^{1}$ Yanhui Ding,$^{1}$ and Shi Shu$^{1}$}\\[3pt]
{\small\itshape $^{1}$\xtumath\\$^{2}$\ncamh}\\[10pt]
\end{center}

\setcounter{secnumdepth}{2}
\setcounter{section}{0}
\setcounter{subsection}{0}
\setcounter{equation}{0}
\setcounter{figure}{0}
\setcounter{table}{0}
\renewcommand{\thesection}{S\arabic{section}}
\renewcommand{\theHsection}{S\arabic{section}}
\renewcommand{\thesubsection}{\Alph{subsection}}
\renewcommand{\theHsubsection}{S\arabic{section}.\Alph{subsection}}
\renewcommand{\theequation}{S\arabic{equation}}
\renewcommand{\theHequation}{S\arabic{equation}}
\renewcommand{\thefigure}{S\arabic{figure}}
\renewcommand{\theHfigure}{S\arabic{figure}}
\renewcommand{\thetable}{S\arabic{table}}
\renewcommand{\theHtable}{S\arabic{table}}

\section{Spherical and Cylindrical Double-Obstacle Profiles and Stress Ordering in Uniaxial Extension}

\subsection{Spherical Superconvergence and Radially Stationary 3D Cylindrical Bessel Profiles}
\begin{figure}[!htbp]
\centering
\includegraphics[width=0.96\textwidth]{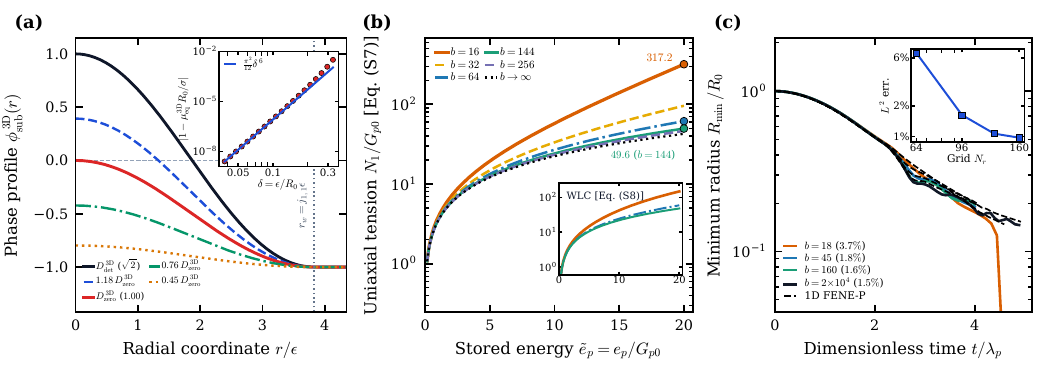}
\caption{Exact double-obstacle profiles, entropic-spring tension inversion across FENE-P and wormlike chains, and capillary-thinning validation. (a)~Cylindrical Bessel profiles $\phi_{\mathrm{sub}}^{\mathrm{3D}}(r/\epsilon)$ [Eq.~(A2) of the End Matter] across $D_{\mathrm{eq}}/D_{\mathrm{zero}}^{\mathrm{3D}}\in[0.45,\sqrt{2}]$ with locked support radius $r_w = j_{1,1}\epsilon \simeq 3.832\,\epsilon$; inset: exact sixth-order spherical equilibrium superconvergence [Eqs.~\eqref{eq:s_spherical_pair} and \eqref{eq:s_superconv}]. (b)~Exact affine uniaxial normal-stress difference $N_1/G_{p0}$ versus stored elastic energy $\tilde{e}_p = e_p/G_{p0}$ [Eq.~\eqref{eq:s_n1}], demonstrating $\partial_b(N_1/G_{p0})|_{\tilde{e}_p}<0$ for every $\tilde{e}_p>0$ and $b>3$; inset: identical strict ordering of $\tau_{\mathrm{ax}}/G_{p0}$ across $b\in\{16,64,144\}$ for Marko--Siggia semiflexible wormlike chains [WLC, Eq.~\eqref{eq:s_wlc}]. (c)~Cross-validation between 2D axisymmetric $(r,z)$ phase-field trajectories (solid) and the 1D slender-filament FENE-P model (dashed) across $b\in\{18,45,160,2\times 10^4\}$ ($1.46\%\text{--}3.70\%$ relative $L^2$ difference); inset: monotone grid convergence ($64\times 192$ to $160\times 480$, down to $0.97\%$) on the benchmark of Clasen \emph{et al.} (2006).}
\label{fig:sm_profiles}
\end{figure}

For the double-obstacle interfacial functional $\mathcal{F}_{\mathrm{DO}}[\phi] = \int_\Omega \frac{2\sigma}{\pi}[\frac{\epsilon}{2}|\nabla\phi|^2 + \frac{1-\phi^2}{2\epsilon} + I_{[-1,1]}(\phi)]\,\mathrm{d}\bm{x}$ at conserved liquid volume, radial stationarity inside the active transition shell $|\phi|<1$ yields the Helmholtz equation
\begin{equation}
\phi''(r) + \frac{d-1}{r}\phi'(r) + \frac{1}{\epsilon^2}\phi(r) = -\frac{\alpha}{\epsilon^2}, \qquad \alpha := \frac{\pi\epsilon}{2\sigma}\mu_\phi,
\label{eq:s_helmholtz}
\end{equation}
subject to free-boundary $C^1$ tangency $\phi(R_\mp) = \pm 1$ and $\phi'(R_\mp) = 0$ on the branch with a saturated core ($R_->0$). In $d=3$ spherical coordinates, $u(r) := r[\phi(r)+\alpha]$ obeys $u'' + \epsilon^{-2}u = 0$ without approximation, giving $H(R_+/\epsilon) - H(R_-/\epsilon) = \pi$ with $H(z) := z - \arctan z$; core detachment ($R_-\to 0^+$) occurs when $R_+/\epsilon = \xi_1 \simeq 4.493409$, the first positive root of $\tan\xi_1 = \xi_1$, so a saturated core ($\phi=+1$) exists whenever the shell midpoint radius $R_0 = \frac{1}{2}(R_- + R_+)$ satisfies $R_0 > \frac{1}{2}\xi_1\epsilon \simeq 2.246705\,\epsilon$ (volume-equivalent radius $R_{\mathrm{mass}} > \xi_1[-\cos\xi_1/(1-\cos\xi_1)]^{1/3}\epsilon \simeq 2.529844\,\epsilon$). Writing $R_\pm = R_0(1 \pm \delta\zeta)$ with $\delta := \epsilon/R_0$, $\zeta = \frac{\pi}{2} + \eta$, and $t := \tan\eta$ reduces the four boundary conditions to the exact algebraic pair
\begin{equation}
\frac{2t}{1 - t^2} = \frac{2\delta^2\zeta}{1 + \delta^2(1 - \zeta^2)}, \qquad \frac{2\mu_{\mathrm{eq}}^{\mathrm{3D}}}{2\sigma/R_0} = \frac{2\zeta}{\pi}\frac{1 - t^2}{(1 + \delta^2 - \delta^2\zeta^2)(1 + \zeta t)}.
\label{eq:s_spherical_pair}
\end{equation}
Series expansion in $\delta$ gives $\zeta(\delta) = \frac{\pi}{2} + \frac{\pi}{2}\delta^2 + \frac{\pi^3}{8}\delta^4 + (\frac{\pi^3}{12} + \frac{\pi^5}{32})\delta^6 + \mathcal{O}(\delta^8)$, for which $\frac{2\zeta}{\pi}(1-t^2) = 1 + \delta^2 - (\frac{\pi^2}{12}+\frac{\pi^4}{16})\delta^6 + \mathcal{O}(\delta^8)$ and $(1+\delta^2-\delta^2\zeta^2)(1+\zeta t) = 1 + \delta^2 - \frac{\pi^4}{16}\delta^6 + \mathcal{O}(\delta^8)$ share the identical $1+\delta^2$ polynomial through $\mathcal{O}(\delta^4)$ as well as $-\frac{\pi^4}{16}\delta^6$. Consequently, both $\mathcal{O}(\delta^2)$ and $\mathcal{O}(\delta^4)$ terms cancel identically in their quotient, yielding sixth-order superconvergence of the spherical equilibrium chemical potential to $2\sigma/R_0$ [Fig.~\ref{fig:sm_profiles}(a), inset]:
\begin{equation}
2\mu_{\mathrm{eq}}^{\mathrm{3D}}(R_0,\epsilon) = \frac{2\sigma}{R_0}\biggl[1 - \frac{\pi^2}{12}\delta^6 - \frac{\pi^4}{16}\delta^8 + \mathcal{O}(\delta^{10})\biggr].
\label{eq:s_superconv}
\end{equation}
Integrating $r^2(\phi+\alpha) = -\epsilon^2(r^2\phi')'$ across $[R_-,R_+]$ gives $\int_{R_-}^{R_+}r^2\phi\,\mathrm{d}r = -\frac{\alpha}{3}(R_+^3-R_-^3)$, yielding $R_{\mathrm{mass}}/R_0 = 1 + \frac{\pi^2(12-\pi^2)}{48}\delta^4 + \frac{\pi^2}{4}\delta^6 + \mathcal{O}(\delta^8)$ with zero $\mathcal{O}(\delta^2)$ shift.

For an axisymmetric 3D liquid cylinder ($d=2$ transverse plane) thinned below the core-detachment diameter $D_{\mathrm{det}}^{\mathrm{3D}}$, the centerline detaches from $+1$ ($\phi'(0)=0$, $|\phi(0)|<1$) while the outer free boundary satisfies $\phi(r_w)=-1$ and $\phi'(r_w)=0$. The regular solution of Eq.~\eqref{eq:s_helmholtz} is $\phi(r) = -1 + C[J_0(r/\epsilon) - J_0(j_{1,1})]$, where outer tangency $-\frac{C}{\epsilon}J_1(r_w/\epsilon) = 0$ locks the support radius at the first positive root of $J_1$, $r_w = j_{1,1}\epsilon \simeq 3.831706\,\epsilon$ [$J_0(j_{1,1}) \simeq -0.402759$; Fig.~\ref{fig:sm_profiles}(a)]. Conservation of cross-sectional liquid area $\frac{\pi}{4}D_{\mathrm{eq}}^2 = \pi\int_0^{r_w}(1+\phi)r\,\mathrm{d}r$ together with $\int_0^{j_{1,1}}\xi J_0(\xi)\,\mathrm{d}\xi = j_{1,1}J_1(j_{1,1}) = 0$ yields
\begin{equation}
\frac{\pi}{4}D_{\mathrm{eq}}^2 = \pi C \epsilon^2\biggl[-J_0(j_{1,1})\frac{j_{1,1}^2}{2}\biggr] \implies C = \frac{D_{\mathrm{eq}}^2}{2j_{1,1}^2\epsilon^2[-J_0(j_{1,1})]},
\end{equation}
establishing Eq.~(A2) of the End Matter with centerline zero-crossing ($\phi(0)=0$) and upper-obstacle detachment ($\phi(0)=+1$) diameters
\begin{equation}
D_{\mathrm{zero}}^{\mathrm{3D}} = j_{1,1}\epsilon\sqrt{\frac{-2J_0(j_{1,1})}{1 - J_0(j_{1,1})}} \simeq 2.903611\,\epsilon, \qquad D_{\mathrm{det}}^{\mathrm{3D}} = \sqrt{2}\,D_{\mathrm{zero}}^{\mathrm{3D}} = 2j_{1,1}\epsilon\sqrt{\frac{-J_0(j_{1,1})}{1 - J_0(j_{1,1})}} \simeq 4.106326\,\epsilon,
\end{equation}
and radial chemical potential $\mu_\star(D_{\mathrm{eq}}) = \frac{2\sigma}{\pi\epsilon}\bigl[1 - \frac{-J_0(j_{1,1})}{1-J_0(j_{1,1})}(D_{\mathrm{eq}}/D_{\mathrm{zero}}^{\mathrm{3D}})^2\bigr]$, which decreases strictly with $D_{\mathrm{eq}}$ on $(0,D_{\mathrm{det}}^{\mathrm{3D}})$ and approaches the finite diffuse limit $2\sigma/(\pi\epsilon)$ as $D_{\mathrm{eq}}\to 0^+$.

\subsection{Analytic Monotonicity Theorem Across FENE-P, Un-Preaveraged Warner FENE, and Wormlike Chains}
For fast affine incompressible uniaxial extension $\bm{C} = \mathrm{diag}(\lambda^2,\lambda^{-1},\lambda^{-1})$ ($\det\bm{C}=1$, $\lambda>1$, $S = \lambda^2 + 2\lambda^{-1} < b$), the dimensionless FENE-P conformational free-energy density is $\tilde{e}_p := e_p/G_{p0} = \frac{b-3}{2}\ln\frac{b-3}{b-S}$, so $f(S) = \frac{b-3}{b-S} = e^u$ and $S - 3 = (b-3)(1 - e^{-u})$ with $u := \frac{2\tilde{e}_p}{b-3} > 0$. Substituting into $\mathrm{tr}\,\bm{\tau}_p/G_{p0} = f(S)S - 3$ yields Eq.~(2) of the Letter:
\begin{equation}
\frac{\mathrm{tr}\,\bm{\tau}_p}{G_{p0}} = b\bigl(e^u - 1\bigr), \qquad \left.\frac{\partial(\mathrm{tr}\,\bm{\tau}_p/G_{p0})}{\partial b}\right|_{\tilde{e}_p} = \biggl(1 - \frac{b}{b-3}u\biggr)e^u - 1 < (1 - u)e^u - 1 < 0,
\end{equation}
for every $\tilde{e}_p > 0$ and $b > 3$, since $\frac{\mathrm{d}}{\mathrm{d}u}[(1-u)e^u] = -u e^u < 0$; at small $\tilde{e}_p$, $\mathrm{tr}\,\bm{\tau}_p/G_{p0} = \frac{2b}{b-3}\tilde{e}_p + \mathcal{O}(\tilde{e}_p^2) \to 2\tilde{e}_p$ as $b\to\infty$. At fixed strain $S > 3$, $\partial_b f(S)|_S = -(S-3)/(b-S)^2 < 0$ likewise holds strictly.

The identical strict inequality holds analytically for the uniaxial normal-stress difference $N_1 = \tau_{zz} - \tau_{rr} = G_{p0} f(S)(\lambda^2 - \lambda^{-1})$ [Fig.~\ref{fig:sm_profiles}(b)]. Factoring $N_1/G_{p0}$ at fixed $\tilde{e}_p > 0$ gives
\begin{equation}
\frac{N_1}{G_{p0}} = \bigl[f(S)(S-3)\bigr]\cdot\frac{\lambda^2 - \lambda^{-1}}{S - 3} = \biggl[2\tilde{e}_p\frac{e^u - 1}{u}\biggr]\cdot\biggl[1 + \frac{3}{\lambda^2 + \lambda - 2}\biggr].
\label{eq:s_n1}
\end{equation}
At fixed $\tilde{e}_p > 0$, $S - 3 = 2\tilde{e}_p\frac{1 - e^{-u}}{u}$ strictly decreases with $u$, and because $\mathrm{d}S/\mathrm{d}\lambda = 2(\lambda^3-1)/\lambda^2 > 0$ for $\lambda > 1$, $\lambda(u)$ strictly decreases with $u$. Hence both positive factors $2\tilde{e}_p(e^u-1)/u$ and $1 + 3/(\lambda^2+\lambda-2)$ strictly increase with $u$. Since $\partial_b u|_{\tilde{e}_p} = -2\tilde{e}_p/(b-3)^2 < 0$, the chain rule gives $\partial_b(N_1/G_{p0})|_{\tilde{e}_p} < 0$ across $\tilde{e}_p > 0$ and $b > 3$ [e.g., at $\tilde{e}_p = 20$, $N_1/G_{p0} = 317.20\;(b=16) > 61.28\;(b=64) > 49.58\;(b=144)$]. Conversely, in sustained uniaxial extension at rate $\dot{\varepsilon}$ ($\mathrm{Wi} = \lambda_p\dot{\varepsilon} \to \infty$), solving $(f - 2\mathrm{Wi})C_{zz} = 1$ and $(f + \mathrm{Wi})C_{rr} = 1$ yields $C_{zz} \to b$, $f \to 2\mathrm{Wi} + 1/b$, and terminal polymer extensional viscosity $\eta_{E,\infty} = \lim_{\dot{\varepsilon}\to\infty}(\tau_{zz}-\tau_{rr})/\dot{\varepsilon} = 2G_{p0}\lambda_p b$ (sixteenfold larger at $b=256$ than at $b=16$, whereas $\eta_{p0} = G_{p0}\lambda_p$ is independent of $b$).

More generally, this inversion is independent of Peterlin pre-averaging across finite-contour entropic springs. For chain density $n$, modulus $G_{p0}=n k_B T$, contour length $L_c$, end-to-end extension $z$, and fractional extension $x = z/L_c \in (0,1)$ with $\tilde{e}_p(x;b) = c_0 b\,\Phi(x)$ and aligned Kramers axial stress $\tau_{\mathrm{ax}}/G_{p0} = c_0 b\,x\Phi'(x)$, one has $(\tau_{\mathrm{ax}}/G_{p0})/\tilde{e}_p = \mathcal{G}(x) := x\Phi'(x)/\Phi(x)$ with $\partial_b x|_{\tilde{e}_p} = -\Phi/[b\Phi'] < 0$. Both un-preaveraged Warner FENE springs [$\Phi_{\mathrm{FENE}}(x) = -\frac{1}{2}\ln(1-x^2)$, $c_0=1$] and Marko--Siggia wormlike chains of persistence length $\ell_p$ [$b = \frac{3}{2}L_c/\ell_p$, $c_0 = \frac{2}{3}$, $\Phi_{\mathrm{WLC}}(x) = \frac{x^2(3-2x)}{4(1-x)}$, $\mathcal{G}_{\mathrm{WLC}}(x) = 2 + \frac{x}{(1-x)(3-2x)}$] satisfy $\mathcal{G}'(x)>0$ on $(0,1)$:
\begin{equation}
\mathcal{G}'_{\mathrm{FENE}}(x) = \frac{4x\bigl[-\ln(1-x^2)-x^2\bigr]}{(1-x^2)^2[\ln(1-x^2)]^2} > 0, \qquad
\mathcal{G}'_{\mathrm{WLC}}(x) = \frac{3 - 2x^2}{(1-x)^2(3-2x)^2} > 0,
\label{eq:s_wlc}
\end{equation}
ensuring $\partial_b(\tau_{\mathrm{ax}}/G_{p0})|_{\tilde{e}_p} < 0$ for every $\tilde{e}_p > 0$ [Fig.~\ref{fig:sm_profiles}(b), inset: WLC at $\tilde{e}_p=20$ gives $\tau_{\mathrm{ax}}/G_{p0}=149.2\;(b=16) > 59.7\;(b=64) > 48.4\;(b=144)$]. Independent un-preaveraged 3D Brownian-dynamics ensembles ($3\times 10^4$ trajectories per fluid across $b\in[16,256]$, matched to $G_{p0}=n k_B T$ and $\eta_{p0}=G_{p0}\lambda_p$ without state clipping) confirm both regimes: coupled elastocapillary pinch-off times grow from $3.82$ to $8.45\,\lambda_p$ (Warner FENE) and $3.73$ to $7.91\,\lambda_p$ (WLC), whereas a fast affine pulse at mean stored energy $\langle\Delta U\rangle=12\,k_B T$ per chain inverts the $\langle N_1\rangle/G_{p0}$ ranking, yielding $11.4\times$ higher normal stress at $b=16$ than at $b=256$ ($470.7$ versus $41.5$, FENE) and $6.1\times$ ($249.9$ versus $40.8$, WLC).

\section{Conservation Diagnostics, 3D Breakup Brackets, and Verification at Matched \texorpdfstring{$(G_{p0},\lambda_p)$}{(Gp0, lambda p)}}

\begin{figure}[!htbp]
\centering
\includegraphics[width=0.96\textwidth]{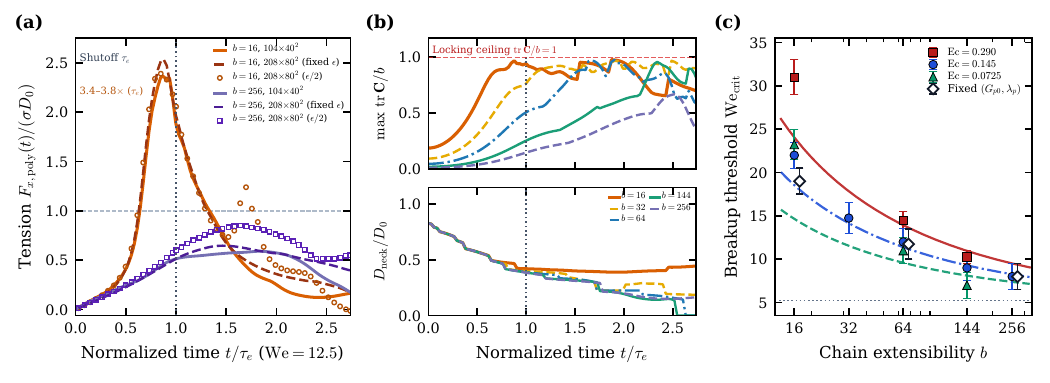}
\caption{Twofold 3D grid convergence of matched-pulse neck mechanics and fourfold elastocapillary modulus sweep in 3D eddy--drop encounters. (a)~Dimensionless midplane axial polymer tension $F_{x,\mathrm{poly}}(t)/(\sigma D_0)$ for $b=16$ and $b=256$ under an identical eddy pulse at matched $(G_{p0},\lambda_p)$ ($\mathrm{We}=12.5$, $\mathrm{Wi}\simeq 57$, $\mathrm{De}_{\mathrm{rec}}=30$; Table~\ref{tab:s_matched}) comparing baseline $104\times 40^2$ ($D_0/\Delta x=10$, solid) against twofold-refined $208\times 80^2$ ($D_0/\Delta x=20$) at fixed $\epsilon/D_0=0.112$ (dashed) and halved $\epsilon/D_0=0.056$ (open symbols), preserving the $3.4\text{--}3.8\times$ tension ratio at shutoff ($t=\tau_e$, vertical dotted; horizontal dashed: $F_{x,\mathrm{poly}}=\sigma D_0$). (b)~Stacked time histories of fractional coil stretch $\max\mathrm{tr}\,\bm{C}(t)/b$ (top, approaching locking $\mathrm{tr}\,\bm{C}/b=1$ prior to shutoff for $b=16,32$) and load-bearing neck thickness $D_{\mathrm{neck}}(t)/D_0$ (bottom) across $b\in\{16,32,64,144,256\}$. (c)~Breakup thresholds $\mathrm{We}_{\mathrm{crit}}$ across a fourfold modulus sweep $\mathrm{Ec}\in\{0.0725,0.145,0.290\}$ at $\mathrm{Wi}=90$ (filled symbols with $A(\mathrm{Ec})=9.45\sqrt{\mathrm{Ec}/0.145}$ curves; Table~\ref{tab:s_brackets}) alongside sweeps varying $U_e$ at fixed $(G_{p0},\lambda_p)$ (open diamonds; Table~\ref{tab:s_matched}).}
\label{fig:sm_pulse}
\end{figure}

Figure~\ref{fig:sm_pulse} and Tables~\ref{tab:s_conserv}--\ref{tab:s_matched} summarize conservation diagnostics across all simulation protocols, the $32$ closed 3D single-drop breakup brackets ($26$ baseline brackets at $\mathrm{Ec}=0.145$ and $6$ variable-modulus brackets across $\mathrm{Ec}\in\{0.0725,0.290\}$), the Oldroyd-B ($b=2\times 10^4$) asymptote, and sweeps varying $U_e$ or applying an identical pulse ($\mathrm{We}=12.5$, $\mathrm{Wi}=56.8$) at matched $(G_{p0},\lambda_p)$.

\begin{table}[!htbp]
\centering
\caption{Mass conservation, zero-surface-tension ($\sigma=0$) tests, reference-map reinitialization jumps, and grid-refinement checks across all simulation protocols.}
\label{tab:s_conserv}
\footnotesize
\setlength{\tabcolsep}{3.6pt}
\renewcommand{\arraystretch}{1.12}
\begin{tabular}{@{}llll@{}}
\toprule
Protocol & Grid / Ensemble & Conservation \& Control Diagnostics & Principal Observation \\
\midrule
$\sigma=0$ tests & \rcell{0.21\textwidth}{Quiescent \& flowing ($64^3\text{--}256^3$)} & \rcell{0.37\textwidth}{Quiescent: $\|\bm{u}\|_{\max}=0$; Flowing: $\|\bm{f}_{\mathrm{cap}}\|_{\max}=|P_{\mathrm{cap}}|_{\max}=0$} & \rcell{0.23\textwidth}{Zero spurious capillary work} \\
Emulsion A & \rcell{0.21\textwidth}{$96^3$ ($13$ runs: $6$ fluids at $\mathrm{We}_L=14,18$ + $1$ CH)} & \rcell{0.37\textwidth}{$|\Delta M|/M_0\le {1.5\times 10^{-14}}$ (${6.1\times 10^{-15}}$ VE); $0.0$ reset jump, no $\bm{C}$ clipping} & \rcell{0.23\textwidth}{Monotonic core arrest; $12$ intact at $b=16,32$ ($\mathrm{We}_L=14$); supports $24\to 18\text{--}19$ ($\mathrm{We}_L=18$)} \\
Emulsion B & \rcell{0.21\textwidth}{$256^3$ ($24$ drops, $\mathrm{Ec}=1.6$)} & \rcell{0.37\textwidth}{$|\Delta M|/M_0\le {5.8\times 10^{-16}}$; $61$ resets ($\Delta\|\bm{\tau}_p\|<{4\times 10^{-18}}$)} & \rcell{0.23\textwidth}{$24$ structures ($47$ vs $36$ swells; $9$ multibead) at $3.3\,T_{\mathrm{eddy}}$} \\
Eddy ($136$ centered) & \rcell{0.21\textwidth}{$104{\times}40^2$ ($122$ baseline + $2$ halved-$c_{\mathrm{stab}}$) + $128{\times}48^2$ ($2$) + $156{\times}60^2$ ($2$) + $208{\times}80^2$ ($8$)} & \rcell{0.37\textwidth}{$|\Delta M|/M_0\le {2.6\times 10^{-14}}$; $1.5\times$ ($156{\times}60^2$) \& $2\times$ ($208{\times}80^2$, $D_0/\Delta x=20$) refinements verify arrest \& scission ($0.0$ jump)} & \rcell{0.23\textwidth}{$32$ baseline brackets + $b=2{\times}10^4$ \& fixed-$(G_{p0},\lambda_p)$ sweeps; $3.4\text{--}4.4\times$ shutoff tension on $208{\times}80^2$} \\
Thinning 2D/1D & \rcell{0.21\textwidth}{Unified $96{\times}288$ ($6$ $b$), $128{\times}384$ ($2$ $b$) \& 1D} & \rcell{0.37\textwidth}{$|\Delta M|/M_0\le {3.5\times 10^{-14}}$; $1.46\%\text{--}3.70\%$ rel.\ $L^2$ vs 1D ($b=18,45,160,{2{\times}10^4}$)} & \rcell{0.23\textwidth}{$b=16\text{--}256$ pinch $4.42\text{--}5.16\,\lambda_p$; $128{\times}384$: $b=16$ ($4.67\,\lambda_p$) vs $b=2{\times}10^4$ ($>4.89\,\lambda_p$)} \\
Bhat Map & \rcell{0.21\textwidth}{$96{\times}288\;(48),\;\le 192{\times}768\;(38)$} & \rcell{0.37\textwidth}{$|\Delta M|/M_0\le {7.5\times 10^{-14}}$; up to $9$ beads ($2h_{\min}=1.27\,\Delta x$)} & \rcell{0.23\textwidth}{Matches Bhat curve on $0.1\le\mathrm{Oh}\le 1$} \\
Clasen Boger & \rcell{0.21\textwidth}{$64{\times}192 \to 160{\times}480$ ($t\le 3.56\,\lambda_p$)} & \rcell{0.37\textwidth}{Rel.\ $L^2$ vs 1D: $6.71\%\to 1.63\%\to 1.07\%\to 0.97\%$ ($0.74\%$ on $t\le 2.96\,\lambda_p$)} & \rcell{0.23\textwidth}{Monotone grid convergence [Fig.~\ref{fig:sm_profiles}(c)]} \\
\bottomrule
\end{tabular}
\end{table}

\begin{table}[!htbp]
\centering
\caption{All $32$ closed 3D single-drop eddy breakup brackets from the $102$ baseline $104\times 40^2$ encounters ($\mathrm{We}_{c0}=5.25\pm 1.25$, exact eddy strain $\dot{\varepsilon}_0\tau_e=3.1031$, zero fitted timescale parameter). Top: $26$ brackets across $b\in\{16,32,64,144,256\}$ at $\mathrm{Ec}=0.145$ compared against the one-parameter Eq.~(3) of the Letter evaluated at $A=9.45$ ($17/26$ direct interval hits, midpoint RMSE $1.90$, binary run accuracy $71/80 = 88.8\%$; unconstrained midpoint OLS gives $A_{\mathrm{OLS}}=9.83\pm 0.49$ with RMSE $1.87$, interval-censored maximum likelihood gives $A=9.98\pm 0.46$, cross-validation holding out one $b$ series at a time yields RMSE $2.03$, and clustering the $16$ high-$\mathrm{Wi}$ brackets into $5$ independent $b$ means gives log--log slope $-0.47\pm 0.05$; in Fig.~3(b) inset of the Letter, $M(\Xi)$ is the inverse-variance weighted mean of $[(\mathrm{We}_{\mathrm{crit}}-\mathrm{We}_{c0})/\mathrm{We}_{c0}]/[A/\sqrt{b-3}]$ across $b$, grouping $\mathrm{Wi}\in\{50,90,110\}$ into six $\Xi$ bins). Bottom: $6$ brackets across $\mathrm{Ec}\in\{0.0725,0.290\}$ at $\mathrm{Wi}=90$ ($\Xi=29.00$), confirming strict $(b-3)^{-1/2}$ inversion at every $\mathrm{Ec}$ and sub-linear modulus dependence ($A_{\mathrm{sqrt}}(\mathrm{Ec})=9.45\sqrt{\mathrm{Ec}/0.145}=24.817\sqrt{\mathrm{Ec}}$ hits $4/6$ intervals with zero extra parameters versus linear $A_{\mathrm{lin}}(\mathrm{Ec})=9.45(\mathrm{Ec}/0.145)=65.172\,\mathrm{Ec}$; HW denotes bracket half-width).}
\label{tab:s_brackets}
\scriptsize
\renewcommand{\arraystretch}{1.00}
\begin{tabular*}{\textwidth}{@{\extracolsep{\fill}}cccccccc}
\toprule
$\mathrm{Ec}$ & $b$ & $\mathrm{Wi}$ & $\Xi = \lambda_p/\tau_e$ & DNS Bracket $[\mathrm{We}_{\mathrm{lo}}, \mathrm{We}_{\mathrm{hi}}]$ & Midpoint $\pm$ HW & Eq.~(3) $\mathrm{We}_{\mathrm{crit}}^{\mathrm{pred}}$ & Runs ($N$) / Status \\
\midrule
$0.1450$ & $16$  & $4$   & $1.29$  & $[8.00,\, 11.50]$  & $9.75 \pm 1.75$  & $13.00$ & $2$ / Below curve \\
$0.1450$ & $16$  & $8$   & $2.58$  & $[17.50,\, 21.00]$ & $19.25 \pm 1.75$ & $15.16$ & $4$ / Above curve \\
$0.1450$ & $16$  & $15$  & $4.83$  & $[12.00,\, 16.00]$ & $14.00 \pm 2.00$ & $16.65$ & $2$ / Below curve \\
$0.1450$ & $16$  & $25$  & $8.06$  & $[14.00,\, 17.50]$ & $15.75 \pm 1.75$ & $17.49$ & $3$ / Inside \\
$0.1450$ & $16$  & $90$  & $29.00$ & $[20.50,\, 23.50]$ & $22.00 \pm 1.50$ & $18.55$ & $4$ / Above curve \\
$0.1450$ & $16$  & $200$ & $64.45$ & $[14.00,\, 19.50]$ & $16.75 \pm 2.75$ & $18.80$ & $3$ / Inside \\
$0.1450$ & $32$  & $8$   & $2.58$  & $[12.50,\, 15.00]$ & $13.75 \pm 1.25$ & $11.89$ & $3$ / Above curve \\
$0.1450$ & $32$  & $25$  & $8.06$  & $[12.50,\, 16.00]$ & $14.25 \pm 1.75$ & $13.45$ & $2$ / Inside \\
$0.1450$ & $32$  & $90$  & $29.00$ & $[13.00,\, 16.50]$ & $14.75 \pm 1.75$ & $14.16$ & $2$ / Inside \\
$0.1450$ & $32$  & $200$ & $64.45$ & $[13.00,\, 16.50]$ & $14.75 \pm 1.75$ & $14.32$ & $2$ / Inside \\
$0.1450$ & $64$  & $4$   & $1.29$  & $[6.50,\, 10.50]$  & $8.50 \pm 2.00$  & $8.83$  & $2$ / Inside \\
$0.1450$ & $64$  & $8$   & $2.58$  & $[8.50,\, 12.50]$  & $10.50 \pm 2.00$ & $9.83$  & $2$ / Inside \\
$0.1450$ & $64$  & $15$  & $4.83$  & $[10.50,\, 13.50]$ & $12.00 \pm 1.50$ & $10.51$ & $4$ / Inside \\
$0.1450$ & $64$  & $50$  & $16.11$ & $[11.00,\, 14.00]$ & $12.50 \pm 1.50$ & $11.23$ & $3$ / Inside \\
$0.1450$ & $64$  & $90$  & $29.00$ & $[10.50,\, 13.50]$ & $12.00 \pm 1.50$ & $11.39$ & $4$ / Inside \\
$0.1450$ & $64$  & $110$ & $35.45$ & $[8.50,\, 11.50]$  & $10.00 \pm 1.50$ & $11.43$ & $4$ / Inside \\
$0.1450$ & $64$  & $200$ & $64.45$ & $[12.50,\, 16.00]$ & $14.25 \pm 1.75$ & $11.51$ & $3$ / Above curve \\
$0.1450$ & $144$ & $4$   & $1.29$  & $[8.50,\, 11.50]$  & $10.00 \pm 1.50$ & $7.60$  & $3$ / Above curve \\
$0.1450$ & $144$ & $8$   & $2.58$  & $[6.50,\, 9.50]$   & $8.00 \pm 1.50$  & $8.26$  & $2$ / Inside \\
$0.1450$ & $144$ & $15$  & $4.83$  & $[10.00,\, 13.00]$ & $11.50 \pm 1.50$ & $8.71$  & $3$ / Above curve \\
$0.1450$ & $144$ & $25$  & $8.06$  & $[6.50,\, 9.50]$   & $8.00 \pm 1.50$  & $8.97$  & $3$ / Inside \\
$0.1450$ & $144$ & $90$  & $29.00$ & $[7.50,\, 10.50]$  & $9.00 \pm 1.50$  & $9.29$  & $3$ / Inside \\
$0.1450$ & $144$ & $200$ & $64.45$ & $[8.00,\, 11.50]$  & $9.75 \pm 1.75$  & $9.36$  & $4$ / Inside \\
$0.1450$ & $256$ & $25$  & $8.06$  & $[9.00,\, 12.00]$  & $10.50 \pm 1.50$ & $8.02$  & $3$ / Above curve \\
$0.1450$ & $256$ & $90$  & $29.00$ & $[6.50,\, 9.50]$   & $8.00 \pm 1.50$  & $8.27$  & $2$ / Inside \\
$0.1450$ & $256$ & $200$ & $64.45$ & $[6.50,\, 9.50]$   & $8.00 \pm 1.50$  & $8.32$  & $2$ / Inside \\
\midrule
$\mathrm{Ec}$ & $b$ & $\mathrm{Wi}$ & $\Xi = \lambda_p/\tau_e$ & DNS Bracket $[\mathrm{We}_{\mathrm{lo}}, \mathrm{We}_{\mathrm{hi}}]$ & Midpoint $\pm$ HW & $\mathrm{We}_{\mathrm{lin}}^{\mathrm{pred}}$ / $\mathrm{We}_{\mathrm{sqrt}}^{\mathrm{pred}}$ & Runs ($N$) / $\sqrt{\mathrm{Ec}}$ Status \\
\midrule
$0.0725$ & $16$  & $90$  & $29.00$ & $[21.50,\, 25.00]$ & $23.25 \pm 1.75$ & $11.90$ / $14.66$ & $6$ / Above curve \\
$0.0725$ & $64$  & $90$  & $29.00$ & $[9.50,\, 12.50]$  & $11.00 \pm 1.50$ & $8.32$ / $9.59$   & $3$ / Inside \\
$0.0725$ & $144$ & $90$  & $29.00$ & $[5.50,\, 8.50]$   & $7.00 \pm 1.50$  & $7.27$ / $8.11$   & $2$ / Inside \\
$0.2900$ & $16$  & $90$  & $29.00$ & $[29.00,\, 33.00]$ & $31.00 \pm 2.00$ & $31.85$ / $24.06$ & $3$ / Above curve \\
$0.2900$ & $64$  & $90$  & $29.00$ & $[13.50,\, 15.50]$ & $14.50 \pm 1.00$ & $17.53$ / $13.93$ & $4$ / Inside \\
$0.2900$ & $144$ & $90$  & $29.00$ & $[9.50,\, 11.00]$  & $10.25 \pm 0.75$ & $13.33$ / $10.96$ & $4$ / Inside \\
\bottomrule
\end{tabular*}
\end{table}

\begin{table}[!htbp]
\centering
\caption{High-extensibility ($b=2\times 10^4$, quasi-Oldroyd-B) asymptote, breakup brackets at matched $(G_{p0},\lambda_p)$ ($\mathrm{De}_{\mathrm{rec}}=30$, $\mathrm{Ec}=0.145$) varying $U_e$ alone (normalized forcing work $\widetilde{W}_{\mathrm{ext}}:=W_{\mathrm{ext}}/(\sigma D_0^2)$ at nominal strain $\dot{\varepsilon}_0\tau_e=3.10$, decreasing at $\mathrm{We}\ge 17.5$ as the stiffened $b=16$ drop resists forcing), and matched-pulse ($\mathrm{We}=12.5$, $\mathrm{Wi}=56.8$) dimensionless midplane neck mechanics $\widetilde{F}_{x,\mathrm{poly}}:=F_{x,\mathrm{poly}}/(\sigma D_0)$ (midplane slab $|x-L_x/2|\le 0.3\,D_0$; internal simulation scale $\rho_l=1$, $D_0=10$, $\sigma=0.45$, so $\sigma D_0=4.5$ and $\sigma D_0^2=45$), where $n_{\phi>-0.25}$ and $n_{\phi>0}$ count periodic $6$-connected components (liquid volume $>0.25\,\Delta x^3$) of $\{\phi>-0.25\}$ and $\{\phi>0\}$.}
\label{tab:s_matched}
\scriptsize
\setlength{\tabcolsep}{0pt}
\renewcommand{\arraystretch}{1.04}
\begin{tabular*}{\textwidth}{@{\extracolsep{\fill}}lcccccc}
\toprule
Series / Protocol & $b$ & $\mathrm{Wi}$ (or range) & Outcome / $[\mathrm{We}_{\mathrm{lo}},\mathrm{We}_{\mathrm{hi}}]$ & $\widetilde{W}_{\mathrm{ext}}$ & $f(\tau_e)\tau_e/\lambda_{p0}$ & $\widetilde{F}_{x,\mathrm{poly}}(\tau_e)$ (peak) \\
\midrule
Quasi-Oldroyd-B ($6$ runs) & $2{\times}10^4$ & $90,\;200$ & $[5.50,\,7.50]$ (Eq.~(3): $5.60$) & -- & $0.016\text{--}0.039$ & -- \\
Matched $(G_{p0},\lambda_p)$ sweep ($9$ runs) & $2{\times}10^4$ & $37.7\text{--}46.8$ & $[5.50,\,8.50]$ ($n_{\phi>-0.25}: 1\to 3$) & $0.46\text{--}0.52$ & $\le 0.083$ & -- \\
Matched $(G_{p0},\lambda_p)$ sweep & $256$ & $40.9\text{--}49.5$ & $[6.50,\,9.50]$ ($n_{\phi>-0.25}: 1\to 2$) & $0.49\text{--}0.53$ & $\le 0.081$ & -- \\
Matched $(G_{p0},\lambda_p)$ sweep & $64$  & $50.8\text{--}59.0$ & $[10.00,\,13.50]$ ($n_{\phi>-0.25}: 1\to 3$) & $0.51\text{--}0.53$ & $\le 0.14$ & -- \\
Matched $(G_{p0},\lambda_p)$ sweep & $16$  & $67.2\text{--}77.8$ & $[17.50,\,20.50]^{\mathrm{a}}$ (main to $\mathrm{We}=23.5$) & $0.35\text{--}0.45$ & $\le 0.90$ & -- \\
\midrule
Matched pulse ($\mathrm{We}=12.5$) & $256$ & $56.76$ & Scission ($n_{\phi>-0.25}=9,\;n_{\phi>0}=5$) & $0.521$ & $0.063$ & $0.52$ ($0.59$) \\
Matched pulse ($\mathrm{We}=12.5$) & $144$ & $56.76$ & Scission ($n_{\phi>-0.25}=7,\;n_{\phi>0}=5$) & $0.521$ & $0.072$ & $0.57$ ($0.66$) \\
Matched pulse ($\mathrm{We}=12.5$) & $64$  & $56.76$ & Scission ($n_{\phi>-0.25}=3,\;n_{\phi>0}=3$) & $0.522$ & $0.106$ & $0.78$ ($0.92$) \\
Matched pulse ($\mathrm{We}=12.5$) & $32$  & $56.76$ & Arrest ($n_{\phi>-0.25}=1,\;n_{\phi>0}=1$)   & $0.523$ & $0.213$ & $1.37$ ($1.48$) \\
Matched pulse ($\mathrm{We}=12.5$)$^{\mathrm{b}}$ & $16$  & $56.76$ & Arrest ($n_{\phi>-0.25}=1,\;n_{\phi>0}=1$)   & $0.515$ & $0.761$ & $1.88$ ($2.36$) \\
\bottomrule
\end{tabular*}
\vspace{2pt}
\begin{flushleft}
$^{\mathrm{a}}$At $\mathrm{We}=20.5$ ($\mathrm{De}_{\mathrm{rec}}=30$, $b=16$), the main $\{\phi>-0.25\}$ filament remains continuous (volume $257.0\,\Delta x^3$, $R_{\mathrm{neck}}=1.17\,\Delta x$) while shedding two symmetric $1.59\,\Delta x^3$ tip micro-satellites (excluded under the $\ge 8$-voxel fragment threshold, so main-body arrest holds through $\mathrm{We}=23.5$, volume $251.6\,\Delta x^3$).\\
$^{\mathrm{b}}$In the midplane neck slab ($|x-L_x/2|\le 0.3\,D_0$, $\{\phi>-0.25\}$) at $t=\tau_e$, local $(\tilde{e}_p,\,N_1/G_{p0})$ equals $(13.05,83.3)$ ($b=16$), $(18.22,58.0)$ ($b=32$), $(16.09,32.7)$ ($b=64$), $(14.60,23.9)$ ($b=144$), and $(14.11,21.7)$ ($b=256$). On twofold-refined $208\times 80^2$ ($D_0/\Delta x=20$), comparing $b=16$ with $b=256$ at $\mathrm{We}=12.5$ gives $E_{\mathrm{poly}}(\tau_e)/(\sigma D_0^2)=0.590$ versus $0.410$ ($26.57$ versus $18.44$ in code units) and $\widetilde{F}_{x,\mathrm{poly}}(\tau_e)=1.96$ versus $0.52$ ($3.80\times$) at $\epsilon/D_0=0.112$, and $0.609$ versus $0.453$ with $\widetilde{F}_{x,\mathrm{poly}}(\tau_e)=2.06$ versus $0.60$ ($3.42\times$) at $\epsilon/D_0=0.056$, where the $b=16$ drop rebounds from $D_{\mathrm{neck}}/D_0=0.46$ to $0.73$. At $\mathrm{We}=17.5$ ($\epsilon/D_0=0.056$), $\widetilde{F}_{x,\mathrm{poly}}(\tau_e)=2.78$ versus $0.66$ ($4.22\times$, final $D_{\mathrm{neck}}/D_0=0.60$ versus $0.24$). At $\mathrm{We}=19.5$ ($\mathrm{Wi}=71.2$, $\epsilon/D_0=0.056$, halved $c_{\mathrm{stab}}=0.325$), $\widetilde{F}_{x,\mathrm{poly}}(\tau_e)=3.00$ versus $0.68$ ($4.44\times$, with neck $\tilde{e}_p=15.4$ versus $18.0$ and $N_1/G_{p0}=161.3$ versus $42.0$); by $\tau_e+3.85\,\tau_{\mathrm{cap}}$, the $b=256$ drop pinches topologically into $n_{\phi>-0.25}=n_{\phi>0}=3$ drops ($\{\phi>-0.25\}$ volumes $192.9,192.9,5.6$ in solver units where $D_0=10$ and $\Delta x=0.5$) whereas the $b=16$ drop rebounds intact ($n_{\phi>-0.25}=1$, $D_{\mathrm{neck}}/D_0=0.94$).
\end{flushleft}
\end{table}

\section{Numerical Discretization, Polymer Energy Ledger, and Laboratory Designs}

\subsection{Self-Contained Discretization, Polymer Energy Ledger, and Shell-Corrected Recoil Cospectra}
All 3D single-drop encounters ($104\times 40^2$, $128\times 48^2$, $156\times 60^2$, and $208\times 80^2$) and $96^3$ multi-drop runs advance on a staggered MAC grid in IEEE-754 double precision without eigenvalue or trace clipping of $\bm{C}$.

For bound-preserving phase transport and capillary coupling, advection of $s=\frac{1}{2}(1+\phi)\in[0,1]$ uses conservative fifth-order semi-Lagrangian CISL-5 reconstruction ($256^3$: fourth-order Lax--Wendroff after solenoidal face projection) with Zalesak flux-corrected transport followed by interfacial diffusion with face-harmonic projected mobility $\bm{M}_\perp$ [Eq.~(A3) of the End Matter], keeping $\phi\in[-1,1]$ to machine precision without post-step clamping. Here $\mu_\phi\in\delta\mathcal{F}_{\mathrm{DO}}/\delta\phi$ derives solely from $\mathcal{F}_{\mathrm{DO}}[\phi]$, whereas $G_p(\phi)$ modulates $\bm{\tau}_p$ constitutively via a smooth quintic ramp $H_5(s)$ rising from $0$ ($s\le s_{\mathrm{th}}$) to $1$ inside the drop [paired with $\lambda_p(\phi)=\lambda_{\min}+(\lambda_{p0}-\lambda_{\min})H_5$, $\lambda_{\min}=\max(4\Delta t,0.02\lambda_{p0})$].

\begin{figure}[!htbp]
\centering
\includegraphics[width=0.96\textwidth]{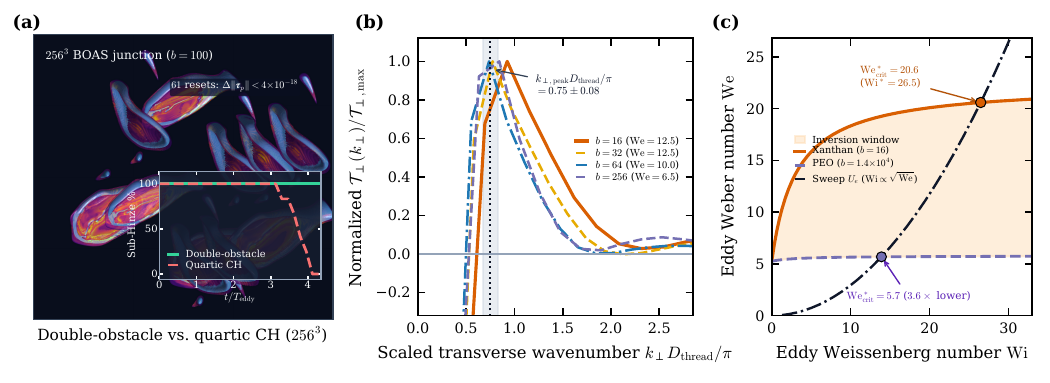}
\caption{Three-dimensional BOAS preservation against Cahn--Hilliard diffusion, shell-corrected cylindrical recoil cospectra, and laboratory realization map. (a)~Three-dimensional BOAS junction dual-isosurface view in the $256^3$ forced emulsion ($b=100$, $61$ exact reference-map resets, $\Delta\|\bm{\tau}_p\|<4\times 10^{-18}$); inset: sub-Hinze drop survival ($100\%$ double-obstacle versus complete dissolution under constant-mobility quartic Cahn--Hilliard). (b)~Shell-corrected 2D cylindrical transverse recoil cospectra $\mathcal{T}_{\perp,\mathrm{iso}}(k_\perp)/\mathcal{T}_{\perp,\max}$ versus $k_\perp D_{\mathrm{thread}}/\pi$ across encounters at matched $(G_{p0},\lambda_p)$ (ordinate truncated at $-0.32$), collapsing at $0.75\pm 0.08$ (shaded). (c)~Experimental $(\mathrm{Wi},\mathrm{We})$ map for Design~I of Table~\ref{tab:lab_designs} [matched xanthan ($b=16.0$) versus PEO ($b=1.4\times 10^4$) at $G_{p0}=1.80\,\mathrm{Pa}$ ($\mathrm{Ec}=0.225$), $\lambda_p=45\,\mathrm{ms}$ ($\mathrm{De}_{\mathrm{rec}}=10.9$)], sweeping $U_e$ along $\mathrm{Wi}\propto\sqrt{\mathrm{We}}$ into the high-$\mathrm{Wi}$ plateau ($\mathrm{Wi}^*=26.5$) to yield a $3.6$-fold threshold reversal ($\mathrm{We}_{\mathrm{crit}}^*=20.6$ versus $5.7$).}
\label{fig:sm_cospectra}
\end{figure}

For the Eulerian reference-map FENE-P update and exact global reinitialization, $\bm{C} = \bm{F}\bm{G}\bm{F}^\top$ evolves from a symmetric positive-definite metric $\bm{G}$ (advected to $\bm{G}_*$) and semi-Lagrangian inverse deformation gradient $\bm{F} = (\nabla\bm{\xi})^{-1}$ of backward reference map $\bm{\xi}(\bm{x},t)$, paired with a local congruence relaxation step solving the cancellation-free Citardauq quadratic $\delta^2 + [S_* + 3\alpha - b + \alpha(b-3)]\delta - \alpha b(b-3) = 0$ for $\delta := b - \mathrm{tr}\,\bm{C}^{n+1} \in (0,b)$ [$\alpha=\Delta t/\lambda_p(\phi)$, $S_*=\mathrm{tr}(\bm{F}\bm{G}_*\bm{F}^\top)$, $f^{n+1}=(b-3)/\delta$] so $\bm{C}^{n+1}\succ\bm{0}$ and $\mathrm{tr}\,\bm{C}^{n+1} < b$ hold algebraically. Whenever $\max_{\bm{x}}\sigma_{\max}(\bm{F})/\sigma_{\min}(\bm{F}) > \kappa_{\mathrm{tol}} \in [3.0,3.2]$, a synchronous global reset assigns $\bm{G}^+ \leftarrow \bm{C}^-$ and $\bm{\xi}^+(\bm{x}) \leftarrow \bm{x}$ ($\bm{F}^+ = \bm{I}$), preserving $\bm{C}^+ = \bm{C}^-$, $\bm{\tau}_p$, and $E_{\mathrm{poly}}$ identically ($0.0$-ULP jump) at the reset instant [Fig.~\ref{fig:sm_cospectra}(a)]. Across each discrete step (reported below in single-drop solver units $\rho_l=1$, $D_0=10$, $\sigma=0.45$, $\sigma D_0^2=45$), $\Delta E_{\mathrm{poly}} = \Delta E_\phi + \Delta E_{\mathrm{SL},G} + \Delta E_{\mathrm{stretch},F} + \Delta E_{\mathrm{relax}} + \Delta E_{\mathrm{reset}}$ with $\Delta E_{\mathrm{reset}}=0.0$ identically; on $[\tau_e,T_{\mathrm{end}}]$ of $(b,\mathrm{We})=(16,17.5)$, $\Delta E_{\mathrm{poly}}=-27.7$ comprises ramp transport $\Delta E_\phi=-16.6$, metric advection $\Delta E_{\mathrm{SL},G}=-5.2$, stretching $\Delta E_{\mathrm{stretch},F}=+127.0$, and relaxation $\Delta E_{\mathrm{relax}}=-132.8$. Because $2h$ centered velocity gradients in $\bm{F}$ carry Fourier factor $\cos^2(k\Delta x/2)$ relative to 1-cell MAC face divergences (resolved $|k_i\Delta x|\le\pi/2$ MAC work $-37.6$ matching conjugate $-\int\bm{\tau}_p:\nabla_{2h}\bm{u}_c\,\mathrm{d}t=-33.1$, versus $+188.4$ near-Nyquist face excess), spectral transfer in Fig.~4(b) of the Letter uses the collocated cell-centered cospectrum $\int_0^\infty\mathcal{T}_{\mathrm{el}\to\mathrm{kin}}(k,t)\,\mathrm{d}k = \int_\Omega \bm{u}_c\cdot(\nabla\cdot\bm{\tau}_p)_c\,\mathrm{d}\bm{x}$ (Parseval-exact to $15$ digits on $256^3$ at $4.3\,T_{\mathrm{eddy}}$: $-174\,P_{\mathrm{cap},L}$ across $k D_L\lesssim 11$ and $+47.3\,P_{\mathrm{cap},L}$ across $k D_L\gtrsim 12$, net $-127\,P_{\mathrm{cap},L}$, corresponding to $-0.122$, $+0.033$, and $-0.089$ in lattice power units), paired with exact $E_{\mathrm{poly}}(t)$ evolution in $96^3$ at $\mathrm{We}_L=18$ ($458\to 189$ in $96^3$ solver units from shutoff to $3.80\,\tau_{\mathrm{cap},L}$ at $b=16$, versus $436\to 1189$ at $b=256$).

Axisymmetric $50:1$ runs include the consistent mass flux $\bm{J}_\rho = -\frac{1}{2}(\rho_l-\rho_g)\bm{M}_\perp\nabla\mu_\phi$ in momentum advection. On $96\times 288$, the $b=2\times 10^4$ filament reaches an end-corner cutoff pinch at $4.57\,\lambda_p$ near $s_{\mathrm{th}}$; refining to $128\times 384$ keeps the $b=2\times 10^4$ filament unpinched past $4.89\,\lambda_p$ while $b=16$ pinches via contour locking at $4.67\,\lambda_p$. In $96^3$ emulsions, Taylor--Green forcing acts over $t_{\mathrm{force}}/\tau_{\mathrm{cap},L}=1.45,1.65$ ($T_{\mathrm{end}}/\tau_{\mathrm{cap},L}=3.40,3.80$) for $\mathrm{We}_L=14,18$. The $256^3$ supercritical emulsion uses a two-relaxation-time \texttt{D3Q19} lattice-Boltzmann solver [$(\tau_+,\tau_-)=(0.5315,1.25)$, $\mathrm{Ma}_0 = 0.146$, $\mathrm{Oh}_{s,L}=0.053$, eddy turnover time $T_{\mathrm{eddy}}=(k_2 U_{\mathrm{amp}})^{-1}$, $\mathrm{Wi}_{\mathrm{TGV}} = \lambda_p k_2 U_{\mathrm{amp}} = 8.5$ ($k_2 = 4\pi/L$, $\lambda_p U_L/D_L = 5.9$), and peak local gradient $\mathrm{Wi}\simeq 120$; Fig.~\ref{fig:sm_cospectra}(a)].

For semi-implicit momentum projection, outcome classification, and spectral diagnostics, matched-density ($\rho_g=\rho_l$, $\eta_{s,g}=\eta_{s,l}$, $\mathrm{Oh}_s=0.0113$) 3D encounters drive a localized solenoidal straining eddy $\bm{u}_{e,0}\propto\nabla\times\bm{\Psi}$ from the fundamental periodic box harmonics $(k_{x0},k_{y0},k_{z0})=(2\pi/L_x,2\pi/L_y,2\pi/L_z)$ modulated by a Gaussian envelope ($\ell_x=1.15D_0$, $\ell_{yz}=0.80D_0$) via cosine-windowed relaxation $\bm{f}_{\mathrm{ext}}=\frac{1.75\,U_e}{2D_0}[1+\cos(\pi t/\tau_e)](\bm{u}_{e,0}-\bm{u})$ ($0\le t<\tau_e$), advancing momentum via $[\rho_l - (\eta_s + \eta_{\mathrm{stab}})\Delta t\,\Delta_h]\bm{u}^* = \rho_l\bm{u}^n + \Delta t(\bm{r}_{\mathrm{expl}}^n - \eta_{\mathrm{stab}}\Delta_h\bm{u}^n)$ (with explicit advection, polymer-stress, capillary, and external-force sum $\bm{r}_{\mathrm{expl}}^n$) before pressure projection, where $\eta_{\mathrm{stab}} = c_{\mathrm{stab}}\Delta t\max_{\bm{x}}\bigl\{G_p(\phi)f(\mathrm{tr}\,\bm{C})[1 + \mathrm{tr}\,\bm{C}/(b-\mathrm{tr}\,\bm{C})]\bigr\}$ ($c_{\mathrm{stab}}=0.65$). Off-center 3D impacts across $\Delta y/R_0\in\{0,0.30,0.50,0.70\}$ on $104\times 48\times 40$ ($\mathrm{We}=12.5$, $\mathrm{Wi}=56.8$) preserve the $3.3\text{--}4.1\times$ shutoff tension ratio and $b=16$ arrest ($n_{\phi>-0.25}=1$) versus $b=256$ multi-core breakup ($n_{\phi>0}\ge 3$). Halving $c_{\mathrm{stab}}$ to $0.325$ on coarse $104\times 40^2$ shifts borderline $(b,\mathrm{Wi},\mathrm{We})=(16,90,20.5)$ to $n_{\phi>-0.25}=3$, whereas $1.5\times$ refinement ($156\times 60^2$, $2.25\times$ smaller $c_{\mathrm{stab}}\Delta t^2$ prefactor) preserves arrest at $\mathrm{We}=20.5$ ($n_{\phi>-0.25}=1$), and $2\times$ refinement ($208\times 80^2$, $D_0/\Delta x=20$) confirms converged tension [Fig.~\ref{fig:sm_pulse}(a)] and resolves topological pinch-off of $b=256$ ($n_{\phi>-0.25}=n_{\phi>0}=3$ by $\tau_e+3.85\,\tau_{\mathrm{cap}}$) versus intact $b=16$ rebound ($n_{\phi>-0.25}=1$, $D_{\mathrm{neck}}/D_0=0.94$) at $\mathrm{We}=19.5$, $\epsilon/D_0=0.056$, and halved $c_{\mathrm{stab}}=0.325$ ($8\times$ smaller $c_{\mathrm{stab}}\Delta t^2$ prefactor; Table~\ref{tab:s_matched}).

Baseline encounter scission is evaluated at $t = \tau_e + 2.85\,\tau_{\mathrm{cap}}$ as $n_{\phi>-0.25} \ge 2$ periodic $6$-connected components ($>0.25\,\Delta x^3$) of $\{\phi > -0.25\}$ (using $\{\phi>0\}$ splits thin-necked dumbbells on $15/102$ borderline runs without altering high-$\mathrm{Wi}$ ordering; emulsion component counts exclude $<8$-voxel sub-grid fragments). Post-shutoff cospectra $\mathcal{T}_{\mathrm{el}\to\mathrm{kin}}(k_m,t)$ bin cell-centered Fourier modes into spherical shells ($\Delta k = 2\pi/L_x$), with $D_{\mathrm{thread}}$ measured at the peak-transfer frame as twice the rms volume-equivalent radius over the central $22\%\text{--}78\%$ of the active filament span. Removing $104\times 40^2$ box mode-count anisotropy via $4\pi k_m^2\Delta k/N_{\mathrm{modes}}(m)$ ($\mathcal{T}_{\mathrm{iso}}$) and evaluating the shell-corrected 2D cylindrical transverse cospectrum $\mathcal{T}_{\perp,\mathrm{iso}}(k_\perp)$ [$\Delta k_{yz}=2\pi/(40\,\Delta x)$] across all $14$ runs at matched $(G_{p0},\lambda_p)$ both yield smooth unimodal recoil bells peaking at $\langle k_{\mathrm{peak}}D_{\mathrm{thread}}/\pi\rangle = 0.76\pm 0.09$ ($\mathcal{T}_{\mathrm{iso}}$) and $0.75\pm 0.08$ [$\mathcal{T}_{\perp,\mathrm{iso}}$, raw $\mathcal{T}_\perp$: $0.76\pm 0.10$, instantaneous $0.80\pm 0.12$; Fig.~\ref{fig:sm_cospectra}(b)], while the positive-band centroid $\langle k_\perp\rangle_+$ shifts upward from $0.96$ to $1.18\,\Delta x^{-1}$ as $\langle D_{\mathrm{thread}}\rangle$ thins from $4.63$ to $3.20\,\Delta x$.

\subsection{Experimental Dimensionless Window and Predicted Polymer--Solvent Realizations}
Combining $\tau_{\mathrm{cap}} = \sqrt{\rho_l R_0^3/\sigma}$ ($R_0=D_0/2$), $\mathrm{Oh}_s = \eta_s/\sqrt{\rho_l\sigma D_0}$, $\mathrm{Ec} = G_{p0}D_0/\sigma$, and $\eta_{p0}\simeq G_{p0}\lambda_p$ gives $\mathrm{De}_{\mathrm{rec}} = \lambda_p/\tau_{\mathrm{cap}} \simeq \sqrt{8}\,(\mathrm{Oh}_s/\mathrm{Ec})(\eta_{p0}/\eta_s)$. Simultaneously achieving inertial deformation ($\mathrm{Oh}_s\lesssim 0.04$), fast-pulse coil stretching ($\mathrm{De}_{\mathrm{rec}}\gtrsim 2$, giving $\Xi\gtrsim 1$ for $\mathrm{We}\gtrsim 8.4$), and $\mathrm{Ec}\gtrsim 0.10$ requires unentangled semidilute solutions ($\eta_{p0}/\eta_s\gtrsim 4$, $c/c^*\sim 1.5\text{--}11$, with $0.1\,\mathrm{M}\;\mathrm{NaCl}$ ionic screening in aqueous glycerol stabilizing ordered double-helical xanthan of persistence length $\ell_p\approx 120\,\mathrm{nm}$ while suppressing polyelectrolyte shear-thinning) with moderate-$b$ semiflexible chains (or semiflexible-versus-flexible pairs at matched $G_{p0}$ and $\lambda_p$), as detailed in Table~\ref{tab:lab_designs} and illustrated in Fig.~\ref{fig:sm_cospectra}(c). Along a homologous series at fixed mass concentration $c$ and $(U_e,D_0)$ ($G_{p0}\propto c/M_w$, $b\propto M_w^{2(1-\nu)}\gg 3$, $\Xi\propto\lambda_p\propto M_w^{3\nu}$), the high-$\Xi$ ceiling scales as $\Delta\mathrm{We}_{\max}\propto M_w^{-\gamma}$ ($\gamma=2-\nu$ for $A\propto\mathrm{Ec}$ or $\frac{3}{2}-\nu$ for $A\propto\mathrm{Ec}^{1/2}$), so $\partial_{M_w}[\Delta\mathrm{We}_{\max}\,\Xi/(1+\Xi)] = 0$ yields a unique interior optimum at $\Xi_{\mathrm{opt}} = (3\nu-\gamma)/\gamma > 0$ whenever $3\nu>\gamma$ (e.g., $\Xi_{\mathrm{opt}}\in[0.25,0.95]$ for $\nu\simeq 0.59$).

\begin{table}[!htbp]
\centering
\caption{Four laboratory aqueous-glycerol ($0.1\,\mathrm{M}\;\mathrm{NaCl}$) droplet-in-oil designs ($298\,\mathrm{K}$; $\rho_l = 1090$, $1112$, and $1085\,\mathrm{kg/m^3}$ in Designs I, II, and III--IV; NaHA: sodium hyaluronate) predicted to reverse capillary-breakup extensional rheometry (CaBER) filament-lifetime rankings under a straining eddy pulse, solving $\mathrm{We}_{\mathrm{crit}}^*$ from Eq.~(3) of the Letter with $A(\mathrm{Ec})=9.45\sqrt{\mathrm{Ec}/0.145}$ along $\mathrm{Wi}=\mathrm{De}_{\mathrm{rec}}\dot{\varepsilon}_0\tau_{\mathrm{cap}}\propto\sqrt{\mathrm{We}}$ (Design~I operates inside the simulated matched-$(G_{p0},\lambda_p)$ regime; homologous Designs~II--IV are Eq.~(3) extrapolations).}
\label{tab:lab_designs}
\scriptsize
\setlength{\tabcolsep}{2.5pt}
\renewcommand{\arraystretch}{1.08}
\begin{tabular}{@{}llccccc@{}}
\toprule
Design ($D_0$, $\sigma$, $\eta_s$, $\mathrm{Oh}_s$) & Polymer Pair ($M_w$) & $b$ & $c/c^*$ & $G_{p0}$ ($\mathrm{Ec}$) & $\lambda_p$ ($\mathrm{De}_{\mathrm{rec}}$) & Vortex $\mathrm{We}_{\mathrm{crit}}^*$ \\
\midrule
\rcell{0.265\textwidth}{I: Matched $(G_{p0},\lambda_p)$\\($1.0\text{ mm}, 8\text{ mN/m}, 3.4\text{ mPa\,s}, 0.036$)} & \rcell{0.18\textwidth}{Xanthan ($3.2\text{ MDa}$) vs\\PEO ($4.0\text{ MDa}$)} & $16.0$ / $1.4{\times}10^4$ & $5.2$ / $3.4$ & \begin{tabular}[t]{@{}c@{}}$1.80\text{ Pa}$\\($0.225$)\end{tabular} & \begin{tabular}[t]{@{}c@{}}$45\text{ ms}$\\($10.9$)\end{tabular} & $20.6$ vs $5.7$ ($3.6\times$) \\
\rcell{0.265\textwidth}{II: Fixed $n$\\($0.75\text{ mm}, 20\text{ mN/m}, 4.8\text{ mPa\,s}, 0.037$)} & \rcell{0.18\textwidth}{Xanthan ($1.6$ vs\\$3.8\text{ MDa}$)} & $9.0$ / $18.4$ & $2.1$ / $9.9$ & \begin{tabular}[t]{@{}c@{}}$2.56\text{ Pa}$\\($0.10$)\end{tabular} & \begin{tabular}[t]{@{}c@{}}$8.1$ / $608\text{ ms}$\\($4.8$ / $355$)\end{tabular} & $18.0$ vs $15.5$ ($1.2\times$) \\
\rcell{0.265\textwidth}{III: Fixed $c=0.20\text{ wt}\%$\\($0.8\text{ mm}, 16\text{ mN/m}, 3\text{ mPa\,s}, 0.026$)} & \rcell{0.18\textwidth}{Xanthan ($1.8$ vs\\$7.2\text{ MDa}$)} & $10.0$ / $31.2$ & $3.1$ / $9.1$ & \begin{tabular}[t]{@{}c@{}}$2.99$ / $0.75\text{ Pa}$\\($0.15$ / $0.04$)\end{tabular} & \begin{tabular}[t]{@{}c@{}}$10.6$ / $995\text{ ms}$\\($5.1$ / $478$)\end{tabular} & $20.5$ vs $10.0$ ($2.1\times$) \\
\rcell{0.265\textwidth}{IV: Fixed $c=0.22\text{ wt}\%$\\($0.8\text{ mm}, 22\text{ mN/m}, 3\text{ mPa\,s}, 0.022$)} & \rcell{0.18\textwidth}{NaHA ($1.2$ vs\\$3.5\text{ MDa}$)} & $213$ / $514$ & $4.8$ / $11.0$ & \begin{tabular}[t]{@{}c@{}}$4.94$ / $1.69\text{ Pa}$\\($0.18$ / $0.06$)\end{tabular} & \begin{tabular}[t]{@{}c@{}}$21.5$ / $805\text{ ms}$\\($12.1$ / $453$)\end{tabular} & $8.5$ vs $6.7$ ($1.3\times$) \\
\bottomrule
\end{tabular}
\end{table}

\end{document}